\documentclass[a4paper,fleqn]{cas-dc}
\usepackage{longtable}
\usepackage{array}
\usepackage{pdflscape}
\usepackage{float}
\usepackage[authoryear]{natbib}
\usepackage{amsmath}
\usepackage{booktabs}
\usepackage{graphicx}
\usepackage{adjustbox}
\usepackage{tikz}
\newcommand{\formatsMain}{PDF (11,443), JPG (4,357), DOC (3,997), XLS (2,665), PPT (2,610), GIF (1,327)}
\newcommand{\formatsOther}{PNG, TIF, DOCX, PPTX, XLSX, BMP}
\newcommand{\nFormatsOther}{185}
\newcommand{\nPresent}{25,139}
\newcommand{\sharePresent}{0.946}
\newcommand{\nExtReformat}{1,257}
\newcommand{\extReformatLost}{99.4}
\newcommand{\nOverwrittenLost}{188}

\newcommand{\nImages}{40}
\newcommand{\nExpected}{26,584}
\newcommand{\nDeleted}{15,329}
\newcommand{\nFragmented}{4,295}

\newcommand{\nPerImageMin}{561}
\newcommand{\nPerImageMax}{799}
\newcommand{\nCandidates}{9,671}
\newcommand{\ciHalfMax}{0.10}
\newcommand{\nComparisons}{275}
\newcommand{\nPairs}{55}

\newcommand{\rScalpelExact}{0.064}
\newcommand{\rPhotorecExact}{0.757}
\newcommand{\rForemostExact}{0.284}
\newcommand{\rTskAllExact}{0.708}
\newcommand{\rTskExact}{0.285}

\newcommand{\rScalpelPrefix}{0.768}
\newcommand{\rPhotorecPrefix}{0.768}

\newcommand{\rScalpelNinety}{0.931}
\newcommand{\rPhotorecNinety}{0.785}

\newcommand{\pPhotorecNinety}{0.652}
\newcommand{\pForemostExpNinety}{0.013}

\newcommand{\dForemostExpTskAllExact}{$-$0.424}
\newcommand{\dForemostExpTskAllNinety}{$+$0.154}
\newcommand{\pScalpelNinety}{0.014}

\newcommand{\nSubstantial}{63}
\newcommand{\nSignificant}{66}
\newcommand{\nSubstantialRule}{85}

\newcommand{\nWithExact}{60}

\newcommand{\nWithScalpel}{51}
\newcommand{\nSensDeleted}{52}

\newcommand{\nSensCommon}{96}

\newcommand{\nSensCommonImages}{25}
\newcommand{\pTwoPhotorec}{$-$0.639}
\newcommand{\pTwoForemost}{$-$0.275}
\newcommand{\pTwoTsk}{$-$0.900}
\newcommand{\pFourRecall}{0.000}

\newcommand{\dScalpelPhotorecExact}{$-$0.693}
\newcommand{\dScalpelPhotorecNinety}{$+$0.146}
\newcommand{\dScalpelForemostExact}{$-$0.220}
\newcommand{\dScalpelForemostNinety}{$+$0.255}
\newcommand{\cAllBoth}{0.711}
\newcommand{\cAllMeta}{0.008}
\newcommand{\cAllCarv}{0.221}
\newcommand{\cAllNone}{0.061}
\newcommand{\cDelBoth}{0.512}
\newcommand{\cDelMeta}{0.001}
\newcommand{\cDelCarv}{0.382}
\newcommand{\cDelNone}{0.105}
\newcommand{\cExactBoth}{0.609}
\newcommand{\cExactMeta}{0.099}
\newcommand{\cExactCarv}{0.170}

\newcommand{\cDelExtCarv}{0.600}
\newcommand{\cDelExtNone}{0.399}

\newcommand{\cNoMetaNone}{0.249}
\newcommand{\cNoMetaCarv}{0.415}
\newcommand{\cExactFragMeta}{0.291}
\newcommand{\cExactFragCarv}{0.048}
\newcommand{\nDelExpected}{15,329}
\newcommand{\cDelCarvAny}{0.894}
\newcommand{\presentNoMeta}{0.754}
\newcommand{\presentExt}{0.794}

\newcommand{\tskReformatFat}{0.898}
\newcommand{\tskReformatExfat}{0.467}

\newcommand{\sPhotorecSimple}{0.974}
\newcommand{\sForemostSimple}{0.856}

\newcommand{\sPhotorecFrag}{0.520}
\newcommand{\sForemostFrag}{0.418}
\newcommand{\sScalpelFrag}{0.953}
\newcommand{\sTskAllFrag}{0.780}

\newcommand{\sPhotorecOver}{0.936}

\newcommand{\sTskAllOver}{0.762}

\newcommand{\sForemostNoMeta}{0.635}
\newcommand{\sScalpelNoMeta}{0.751}
\newcommand{\sTskAllNoMeta}{0.336}

\newcommand{\sPhotorecExt}{0.585}

\newcommand{\sTskAllExt}{0.425}

\newcommand{\wScalpelInt}{56}
\newcommand{\oPhotorec}{0.996}

\newcommand{\xPhotorec}{31,990}

\newcommand{\ePhotorec}{0.334}

\newcommand{\xScalpel}{1,811,916}
\newcommand{\jScalpel}{0.344}

\newcommand{\wScalpelExp}{51.7}

\newcommand{\wForemostExp}{19.0}

\newcommand{\oPhotorecAll}{0.456}

\newcommand{\jPhotorecAll}{0.544}

\newcommand{\oScalpelThree}{0.999}

\newcommand{\kScalpelThree}{0.996}

\newcommand{\nInternalFiles}{15}

\newcommand{\internalShare}{0.0006}
\newcommand{\scalpelWrittenTB}{1.2}
\newcommand{\greedyWorst}{1,509}
\newcommand{\greedyWorstName}{Scalpel}
\newcommand{\greedyWorstRule}{0.2 and decodable}
\newcommand{\nInternalCheck}{86}
\newcommand{\blockGapMax}{0.004}
\newcommand{\inPlacePhotorec}{0.995}
\newcommand{\inPlaceScalpel}{0.300}

\newcommand{\orderMin}{0.997}

\newcommand{\gForemostExpNinety}{$+$0.197}

\newcommand{\gScalpelExpExact}{$+$0.103}

\newcommand{\delTskAllNinety}{0.512}
\newcommand{\commonScalpelThreeExact}{0.577}
\newcommand{\commonPhotorecExact}{0.861}

\newcommand{\delPhotorecNinety}{0.765}

\newcommand{\nCostMeasured}{12}
\newcommand{\costCpuShareMax}{0.24}
\newcommand{\costCpuShareMaxName}{Foremost}
\newcommand{\costQuickMaxMin}{11}
\newcommand{\costPhotorecAllH}{2.1}
\newcommand{\costPhotorecAllCpu}{99}
\newcommand{\costSlowMinH}{5.7}
\newcommand{\costSlowMaxH}{6.5}
\newcommand{\costScalpelGB}{490}
\newcommand{\costScalpelRatio}{28}
\newcommand{\costPeakOthersMax}{223}
\newcommand{\costScalThreeCores}{12}
\newcommand{\costScalThreeFourCores}{10}
\newcommand{\costScalThreeH}{8.9}
\newcommand{\costScalThreeFourH}{14.6}
\newcommand{\costScalThreePeakGiB}{57.7}
\newcommand{\costScalThreeFourPeakGiB}{32.8}
\newcommand{\costTskDeleted}{4,835}
\newcommand{\costTskDeletedGB}{2.5}
\newcommand{\costTskTimes}{7}
\newcommand{\costTskOrphans}{35}
\newcommand{\costTskOrphanNames}{25}
\newcommand{\costTskOrphanGB}{14.9}
\newcommand{\costTskOrphanMaxGiB}{4}
\newcommand{\costTskMainImages}{18}
\newcommand{\costTskMainExcessKB}{4.1}

\newcommand{\nistScalpelExact}{2}
\newcommand{\nistScalpelNinety}{63}
\newcommand{\nistScalpelAuto}{24}
\newcommand{\nistScalpelOutputs}{164,077}
\newcommand{\nistExpected}{108}
\newcommand{\nistImages}{18}
 
\begin{document}
\let\WriteBookmarks\relax
\def\floatpagepagefraction{1}
\def\textpagefraction{.001}
\emergencystretch=1.5em
\shorttitle{The matching rule makes the ranking}
\shortauthors{T. Gernot}

\title [mode = title]{The matching rule makes the ranking: an evaluation of file carving and deleted-file recovery tools with a preregistered analysis}

\author[1]{Tanguy Gernot}[orcid=0000-0002-0759-9605]
\cormark[1]
\ead{tanguy.gernot@cnrs.fr}
\credit{Conceptualization, Methodology, Software, Validation, Formal analysis, Investigation, Data curation, Writing -- original draft, Writing -- review and editing, Visualization}

\affiliation[1]{organization={Universit\'e Caen Normandie, ENSICAEN, CNRS, Normandie Univ, GREYC UMR 6072},
            addressline={F-14000 Caen},
            country={France}}

\cortext[1]{Corresponding author}

\begin{abstract}
An evaluation of file recovery tools must decide when a file counts as recovered: byte for
byte, as the start of an output, by a share of its bytes, or as soon as part of it decodes.
Published evaluations each fix one rule. We measured twelve configurations of PhotoRec,
Foremost, Scalpel, Scalpel3 and tsk\_recover on \nImages{} disk images (FAT32, exFAT, ext4 and
NTFS; simple, fragmented, overwritten and reformatted) that hold \nExpected{} files whose
position is known byte by byte. Each output is located in the image and matched to the
expected files by an optimal one-to-one assignment, under five rules. The analysis and its
decision criterion were preregistered after the measurements and before any aggregate result was
computed. The rule changes
the order of the configurations: we found \nSubstantial{} substantial pairwise inversions,
\nWithExact{} of them between the exact rule and another one. Scalpel is last under the
exact rule (recall \rScalpelExact) and first under 90\% coverage (\rScalpelNinety), with a
strict precision of \pScalpelNinety{} and \wScalpelInt~GB written per GB of image; PhotoRec
leads under the exact rule (\rPhotorecExact). File-system metadata and carving are
complementary: of the files deleted or left without metadata, 51\% are recovered by both,
38\% by carving only and 0.1\% by metadata only, and on ext4 tsk\_recover recovers no
deleted file. Three of the four
predictions declared from pilots were confirmed. An evaluation of recovery tools should
state its matching rule, and report precision and written volume with recall.
\end{abstract}


\maketitle

\section{Introduction}

A deleted file can be recovered in two ways. As long as the file system keeps a record of
it, a tool reads this record and the blocks that it points to. When the record is gone,
after a reformat or once the entry has been reused, a carver searches the raw bytes for
file signatures and structures. Examiners use both, and tool evaluations tell them what to
expect from each.

An evaluation compares the files that a tool writes with the files that the image is known
to contain, and it needs a rule to decide when an expected file counts as recovered. The
rule is rarely discussed. The test reports of the NIST Computer Forensics Tool Testing
program give a manual label to each carved file, from ``complete no flaws'' to ``failed to
display'' \citep{cfttphotorec2024,cfttscalpel2024}. AutoDFBench automates these test suites
and counts a carved file as a true positive when it decodes and its byte-level similarity
to the original is at least 20\% \citep{wickramasekara2026}. Other rules are possible: the output is
the expected file byte for byte, the output starts with the expected file, the outputs
contain most of its bytes. A carver that writes the right bytes followed by the rest of
the disk fails the first of these rules and passes the others. A carver that writes
thousands of overlapping pieces can pass a coverage rule for nearly every file.

This article asks whether the matching rule changes the order of the tools. We measure it
on images whose content is known byte by byte, under five rules, with the same outputs. The
contributions are the following.
\begin{itemize}
\item An evaluation method in which the truth is the position of every byte of every
expected file, each output is located in the image, and expected files are matched to
outputs by an optimal one-to-one assignment computed for each rule.
\item A dataset of \nImages{} images on four file systems and four scenarios, in which the
deletions are made by the mounted file system; its forgers and its byte-level ground truth
are public, and the images are available on request.
\item A comparison, on the same images, of carving and of recovery from file-system
metadata, with twelve configurations of five tools, default and expert.
\item An analysis whose criterion and predictions were deposited before any aggregate
result was computed \citep{prereg}.
\end{itemize}

\section{Background and related work}

\paragraph{Tools}
PhotoRec \citep{grenier2024} recovers files by their signatures and checks the structure of
many formats. Foremost \citep{kendall2010} and Scalpel \citep{richard2005,richard2024} carve
from a header to a footer, or to a maximum size when the format has no footer; Foremost also
has built-in types, for which it parses the structure of the file. Scalpel3 is a recent
rewrite that runs many threads and recovers fragmented files as well as contiguous ones;
each file type has its own code, which validates a file and reassembles its fragments
\citep{waguespack2026,richard2026}. The Sleuth Kit \citep{carrier2026} reads file-system
metadata, and its command tsk\_recover extracts the files of an image, deleted or allocated.

\paragraph{Carving and fragmentation}
\citet{garfinkel2007} studied the carving of contiguous and fragmented files with object
validation, and \citet{pal2009} surveyed the evolution of file carving. Fragmentation on
real NTFS volumes was measured by \citet{vandermeer2021}, and \citet{vandermeer2024}
proposed a method to detect the fragmentation point of a JPEG file. For ext4 and XFS,
\citet{kim2021} proposed a framework based on The Sleuth Kit to extract and recover
files. \citet{huijsmans2026} proposed a method to carve files whose fragments are out of
order.

\paragraph{Evaluations}
\citet{laurenson2013} compared the performance of file carving tools. The DFRWS 2006 and
2007 forensic challenges released carving test images with the list of the files they
contain \citep{dfrws2006,dfrws2007}. For metadata-based recovery, the NIST program defined a
test strategy \citep{lyle2012}; \citet{meyer2019} built a set of reference file-system images
to test such tools against the NIST guidelines, and reported that many widely used tools do
not meet all of them. The NIST program
publishes test images of graphic files, with contiguous, non-aligned and fragmented
layouts, and test reports per tool, among them PhotoRec 7.2-WIP and Scalpel 1.60
\citep{cfttphotorec2024,cfttscalpel2024}. AutoDFBench 1.0 turns the test suites of this
program into an automated benchmark, with a ground truth for each test case
\citep{wickramasekara2026}. Its carving score matches each carved file to the closest
original by a perceptual hash and applies the rule quoted above; its authors note that the
framework does not yet assess which share of a file was carved. Scalpel3 was evaluated by
its authors on more than 80,000 files, laid out contiguously and in three fragmented layouts:
with gaps, with blocks out of order, and with both \citep{waguespack2026}.

To our knowledge, no published evaluation measures the effect of the matching rule on the
order of the tools, and none compares carvers with metadata-based recovery on the same
images with a common truth.

\section{Evaluation method}
\label{sec:method}

The definitions below were written before the campaign and are implemented by a reference
module of the deposit, with one test per definition.

\subsection{Truth: the layout}

For each image, the layout gives the position of every byte of every expected file, as a
list of fragments (position in the image, length, position in the file). A fragment
without a position is a hole of a sparse file, read as zeros; bytes that were overwritten
are listed as lost. For file-system images, the layout is read from the metadata, deleted
files included, and otherwise found by a search of the file content sector by sector. Every
layout is verified: read back from the image, it must give the file again (SHA-256), lost
bytes excepted.

\subsection{Locating an output}

An output is a file written by a tool. It is split into segments copied from the image, by
searching needles of 4,096, 512 then 64 bytes. When a passage occurs in several places
(zeros, padding), the search prefers the continuation of the previous segment, then the
continuation of the same expected file, then an occurrence inside an expected file. The
layout then assigns each byte of the output to an expected file and a position in it, or
to nothing. As an internal check, an output that is an exact copy of an expected file must
be covered at 100\%.

\subsection{Measures}

For an expected file $F$ and an output $R$:
\begin{itemize}
\item the \emph{coverage} of the pair $(R, F)$ is the number of distinct bytes of $F$
present in $R$, divided by $|F|$; the coverage of $F$ over all outputs is defined in the
same way, in bytes and in blocks of 512 and 4,096 bytes;
\item the \emph{purity} of $R$ is the share of its bytes that come from its majority
expected file;
\item the \emph{order} of a pair is the share of $F$ present in $R$ in increasing
positions;
\item \emph{in place} is the share of the bytes of $F$ that are at the same position in
$R$. It separates a usable copy from an output in which all bytes are present but shifted.
\end{itemize}

\subsection{Rules}

Five rules decide whether a pair $(R, F)$ counts:
\begin{itemize}
\item \emph{exact}: $R = F$, byte for byte;
\item \emph{prefix}: $R$ starts with $F$, up to the last 512 bytes of $F$; what follows in
$R$ is not penalised;
\item \emph{coverage 0.9} and \emph{coverage 0.5}: the coverage of the pair is at least 0.9
or 0.5;
\item \emph{0.2 and decodable}: the coverage is at least 0.2 and $R$ is decoded by the
decoder of its format. This follows the rule of AutoDFBench, which measures instead a
byte-by-byte similarity of the two files (Section~\ref{sec:nist} compares them). It is
judged only when $F$ itself decodes.
\end{itemize}
The decoders are pinned: Pillow 11.3.0 for images (full load), the ZIP reader of Python for
ZIP and Office Open XML files (CRC of each member), PyMuPDF 1.25.5 for PDF (each page
interpreted), olefile 0.47 for the older Office formats, and pillow-heif 1.8.1 for HEIC.
The specification also measures prefixes with tolerances of 0 and 4,096 bytes; the
preregistered analysis uses 512.

\subsection{Assignment, recall and precision}

For each rule, expected files and outputs form a bipartite graph in which an edge links a
pair with at least one byte in common. An optimal one-to-one assignment, computed with the
Hungarian algorithm \citep{kuhn1955}, maximises first the number of pairs that pass the
rule, then the total overlap. A greedy assignment by decreasing overlap is computed as a
check. An expected file is \emph{recovered} when its assigned pair passes the rule.
Recall is the number of recovered files divided by the number of expected files, and
\emph{strict precision} is the number of recovered files divided by the number of outputs.

\subsection{Output classes}

Strict precision counts as wrong every output that is not the single match of an expected
file. To describe what the outputs are, each receives a class from its best pair:
complete expected file (coverage and purity at least 0.9), usable truncation (coverage at
least 0.2 and decodable), piece of an expected file (purity at least 0.9, coverage below
0.2: a thumbnail, a header, an embedded object), valid object that is not expected (purity
below 0.5 but decodable), and junk. \emph{Operational precision} is the share of the
outputs in the first three classes. The written volume is the number of bytes of the
outputs per GB of image.

\section{Dataset}
\label{sec:dataset}

The files come from the 17,500-file dataset of \citet{dubettier2023}, which gathers
govdocs1 documents \citep{garfinkel2009}, pictures collected on the internet and the output
of format converters. We kept the files of 15 extensions that carvers handle (PDF, JPEG, PNG, GIF,
BMP, TIFF, ZIP, and the old and new Office formats), between 4,096 bytes and 8~MiB:
\nCandidates{} candidates.

Each of the \nImages{} images is a volume of 512~MiB, formatted as FAT32, exFAT, ext4 or
NTFS and mounted in a Linux container. Files drawn from the candidates are written until
about 60\% of the space is used, and one of four scenarios is applied through the mounted
file system:
\begin{itemize}
\item \emph{simple}: half of the files are deleted;
\item \emph{fragmented}: files are written four at a time, interleaved in chunks of 64~KiB
that are each synchronised, then half are deleted;
\item \emph{overwritten}: half of the files are deleted, then new files are written, for
about 40\% of the deleted volume;
\item \emph{without metadata}: nothing is deleted, and the volume receives a quick
reformat.
\end{itemize}
File systems and scenarios are assigned in turn, which gives two or three images per
combination (Table~\ref{tab:dataset}). The layouts place \nExpected{} files, between
\nPerImageMin{} and \nPerImageMax{} per image, all verified; \nFragmented{} are in several
fragments. The most frequent formats are \formatsMain; the others (\formatsOther) account
for \nFormatsOther{} files. In the analyses on deleted files,
the \nDeleted{} files concerned are those deleted by the scenario and all files of the
reformatted images. A file of the corpus can appear in several images; the statistical unit
is the image.

Not every expected file is still in its image. In the overwritten scenario, the new files
overwrite deleted data on ext4 and NTFS, and almost never on FAT32 and exFAT:
\nOverwrittenLost{} files have lost more than 10\% of their bytes.
In the scenario without metadata, the quick format of ext4 discards the blocks of the
volume by default (we checked it with the same version of the formatting tool, mke2fs
1.47.2, on a volume of random bytes): \extReformatLost\% of the bytes of the \nExtReformat{} files of the two
reformatted ext4 images are gone, and no tool can recover them. These files stay among the
expected files, as preregistered. Overall, \nPresent{} expected files (\sharePresent) have
at least 90\% of their bytes in the image; this share is the highest recall that a tool can
reach under coverage 0.9, and we report it next to the results.

A mount is not reproducible byte for byte from one kernel to another. The images
themselves are therefore the reference: their SHA-256 digests, the kernel version and the
versions of the formatting tools are in the manifest.

\begin{table*}[!htbp]
\centering
\caption{Images per file system and scenario, with the number of expected files in
parentheses; number of files deleted or left without metadata, and number of files that
still have at least 90\% of their bytes in the image.}
\label{tab:dataset}
\small
\adjustbox{max width=\linewidth}{\begin{tabular}{lrrrrr}
\toprule
 & Simple & Fragmented & Overwritten & Without metadata & Total \\
\midrule
FAT32 & 3 (1,960) & 3 (1,865) & 2 (1,510) & 2 (1,251) & 10 (6,586) \\
exFAT & 3 (1,980) & 3 (1,909) & 2 (1,462) & 2 (1,275) & 10 (6,626) \\
ext4 & 3 (1,885) & 3 (2,008) & 2 (1,506) & 2 (1,257) & 10 (6,656) \\
NTFS & 3 (1,847) & 3 (2,030) & 2 (1,512) & 2 (1,327) & 10 (6,716) \\
\midrule
Total & 12 (7,672) & 12 (7,812) & 8 (5,990) & 8 (5,110) & 40 (26,584) \\
Deleted or without metadata & 3,832 & 3,903 & 2,484 & 5,110 & 15,329 \\
Still in the image & 7,672 & 7,812 & 5,802 & 3,853 & 25,139 \\
\bottomrule
\end{tabular}
 }
\end{table*}

\section{Tools and measurement}
\label{sec:tools}

\begin{table*}[!htbp]
\centering
\caption{Configurations measured, and number of images with a result out of \nImages. The
default configuration is the tool run without any setting; the expert configuration is
the same for all images.}
\label{tab:tools}
\small
\begin{tabular}{llp{9.2cm}r}
\toprule
Tool & Configuration & Settings & Results \\
\midrule
PhotoRec 7.2 & default & no partition, search of the whole image & 40 \\
 & all formats & all signatures enabled & 40 \\
 & expert & brute-force reassembly, corrupted files kept, 512-byte blocks & 39 \\
Foremost 1.5.7 & default & shipped configuration & 40 \\
 & expert & two merged passes: built-in types with indirect-block detection, then the 37
shipped entries of the types without built-in extraction & 40 \\
Scalpel 1.60 & default & shipped configuration with all its lines uncommented (it enables
none by default) & 40 \\
 & expert & files without footer kept; graphics section of the NIST configuration and the
other shipped lines & 40 \\
Scalpel3 3.53.0 & 4,096-byte blocks & all validators & 25 \\
 & 512-byte blocks & without the ELF validator & 2 \\
tsk\_recover 4.12.1 & default & deleted files only & 40 \\
 & all files & allocated and deleted files & 40 \\
tsk\_recover 4.15.0 & default & deleted files only & 40 \\
\bottomrule
\end{tabular}
\end{table*}

Twelve configurations of five tools were measured (Table~\ref{tab:tools}). The expert
configuration of a tool is what a competent examiner would choose for this task without
knowing the content of the images: one configuration for all images, every format that the
tool can extract, each choice taken from the documentation of the tool or from a published
practice, such as the settings of the NIST reports. These configurations were frozen
before any measurement of the \nImages{} images. Several configurations of the same tool
are compared on purpose; they are configurations, not independent algorithms.

By default, tsk\_recover extracts deleted files only; its other configuration extracts
allocated files too, and it is the one that stands for metadata-based recovery in the
comparison with carving. Scalpel3 could not run with its defaults: its default block size
of 512 bytes is refused by its ELF validator, which is enabled by default. We measured
the two ways out, 512-byte blocks without this validator and 4,096-byte blocks with all
validators.

PhotoRec, Foremost, Scalpel and tsk\_recover 4.12.1 are the Debian 13 packages, pinned by
their digests at a dated snapshot and run with their own libraries. tsk\_recover 4.15.0 and
Scalpel3 were built from their official sources, Scalpel3 with the ONNX Runtime library
of conda-forge. The campaign ran on a shared laboratory
server, with a time limit per image fixed before the first measurement: 2~h, and 4~h for
Scalpel3. Each image was evaluated when it was measured, and the outputs were then
deleted; the per-image evaluations are the data of this article.

Nine configurations have a result on every image. PhotoRec expert exceeded the time limit
on one image. Scalpel3 with 4,096-byte blocks has a result on 25 images: it exceeded the
time limit on nine and failed on six (five fatal errors reported by the tool itself and
one segmentation fault). Scalpel3 with 512-byte
blocks failed on 38 images. We located the fault of the first image with a debugger: in
its MP3 reassembly, a block count computed as an unsigned integer wraps below zero and a
block vector is resized to $2^{64}-2$ blocks. No fault of the measuring instrument was
found, and no image was measured again.

\section{Analysis}
\label{sec:analysis}

The acquisition and the per-image evaluations were completed before the analysis was
preregistered. The deposit \citep{prereg} therefore fixes what is done with existing
per-image evaluations; it states what had been seen before (log lines for about ten
images, read while the campaign ran) and contains the SHA-256 digest of every per-image
result file. No aggregate recall, precision or ranking had been computed. A merge step
chained by mistake after the first batch of measurements failed before writing any
aggregate; the deposit describes it.

\paragraph{Aggregation}
Recall and precision are ratios of sums over the images. The statistical unit is the
image: intervals are percentile intervals of a bootstrap over images (2,000 resamples,
fixed seed), and differences between configurations are paired on the same resamples. The
$p$-value of a difference is two-sided, from the bootstrap standard error corrected by
$\sqrt{n/(n-1)}$ and a Student law with $n-1$ degrees of freedom. On simulated campaigns
of 40 images this test gave 4.8\% false alarms at the 5\% level. An image without a
result for a configuration counts with nothing recovered. A configuration with a result on
fewer than half of the images is removed from the ranking and named: this is the case of
Scalpel3 with 512-byte blocks.

\paragraph{Primary criterion (Q1)}
Does the matching rule change the relative order of the configurations? An
\emph{inversion} between two rules, for two configurations, is a recall difference that is
significant under both rules, with opposite signs; it is \emph{substantial} if the absolute
difference is at least 0.01 under both (about 266 of the \nExpected{} expected files). Significance is at 0.05 after a Holm correction
over all comparisons of the five rules, \nComparisons{} for the \nPairs{} pairs of ranked
configurations. Q1 is answered yes if at least one substantial inversion is found.

\paragraph{Secondary questions}
Q2: what does carving recover that metadata does not, and the reverse? For each expected
file, we record whether it is recovered by metadata (tsk\_recover, all files), by carving
(at least one of the nine carving configurations), by both or by neither. Q3: how does
each configuration behave per scenario and per file system? Q4: with what precision and
written volume, and does the expert configuration change the result of a tool? These
analyses are descriptive.

\paragraph{Predictions}
Four predictions were declared from pilots on other images, with their configurations,
rules and directions: (P1) Scalpel is below PhotoRec and Foremost under the exact rule and
above them under coverage 0.9; (P2) among the four default configurations, Scalpel has the
lowest strict precision under coverage 0.9; (P3) on deleted files under coverage 0.9,
tsk\_recover recovers more than PhotoRec and than Foremost in the fragmented scenario, and
PhotoRec more than tsk\_recover in the overwritten and without-metadata scenarios; (P4) on
the ten ext4 images, the recall of tsk\_recover on deleted files is below 0.01.

\section{Results}
\label{sec:results}

\subsection{Rankings under the five rules}

\begin{table*}[!htbp]
\centering
\caption{Recall under the five rules, over all expected files, and strict precision under
two of them (\nImages{} images; best recall of each rule in bold). Configurations are
ordered by their recall under the exact rule.}
\label{tab:main}
\small
\adjustbox{max width=\linewidth}{\begin{tabular}{lrrrrrrr}
\toprule
 & \multicolumn{5}{c}{Recall} & \multicolumn{2}{c}{Strict precision} \\
\cmidrule(lr){2-6}\cmidrule(lr){7-8}
Configuration & Exact & Prefix & Coverage $\geq$ 0.9 & Coverage $\geq$ 0.5 & $\geq$ 0.2, decodable & Exact & Coverage $\geq$ 0.9 \\
\midrule
PhotoRec & \textbf{0.757} & \textbf{0.768} & 0.785 & 0.794 & 0.800 & 0.629 & 0.652 \\
PhotoRec, expert & 0.747 & 0.760 & 0.797 & 0.835 & 0.800 & 0.400 & 0.427 \\
tsk\_recover, all files & 0.708 & 0.708 & 0.719 & 0.738 & 0.715 & 0.946 & 0.960 \\
PhotoRec, all formats & 0.489 & 0.497 & 0.509 & 0.519 & 0.527 & 0.070 & 0.073 \\
Scalpel3, 4,096-byte blocks & 0.364 & 0.373 & 0.373 & 0.374 & 0.378 & 0.972 & 0.996 \\
tsk\_recover 4.12.1 & 0.285 & 0.286 & 0.296 & 0.316 & 0.292 & 0.878 & 0.914 \\
tsk\_recover 4.15.0 & 0.285 & 0.286 & 0.296 & 0.316 & 0.292 & 0.878 & 0.914 \\
Foremost & 0.284 & 0.636 & 0.676 & 0.715 & 0.699 & 0.121 & 0.289 \\
Foremost, expert & 0.284 & 0.634 & 0.872 & 0.931 & 0.778 & 0.004 & 0.013 \\
Scalpel, expert & 0.167 & 0.741 & 0.928 & \textbf{0.946} & 0.831 & 0.002 & 0.013 \\
Scalpel & 0.064 & \textbf{0.768} & \textbf{0.931} & \textbf{0.946} & \textbf{0.901} & 0.001 & 0.014 \\
\bottomrule
\end{tabular}
 }
\end{table*}

\begin{figure*}[!htbp]
\centering
\adjustbox{max width=\linewidth}{\begin{tikzpicture}[font=\footnotesize]
\node[align=center, text width=2.3cm] at (0.00,0.75) {Exact};
\draw[gray!40] (0.00,-0.28) -- (0.00,-5.48);
\node[align=center, text width=2.3cm] at (2.60,0.75) {Prefix};
\draw[gray!40] (2.60,-0.28) -- (2.60,-5.48);
\node[align=center, text width=2.3cm] at (5.20,0.75) {Coverage $\geq$ 0.9};
\draw[gray!40] (5.20,-0.28) -- (5.20,-5.48);
\node[align=center, text width=2.3cm] at (7.80,0.75) {Coverage $\geq$ 0.5};
\draw[gray!40] (7.80,-0.28) -- (7.80,-5.48);
\node[align=center, text width=2.3cm] at (10.40,0.75) {$\geq$ 0.2, decodable};
\draw[gray!40] (10.40,-0.28) -- (10.40,-5.48);
\draw[solid, thick] (0.00,-0.48) -- (2.60,-0.48) -- (5.20,-2.40) -- (7.80,-2.40) -- (10.40,-1.44);
\fill (0.00,-0.48) circle (1.3pt);
\fill (2.60,-0.48) circle (1.3pt);
\fill (5.20,-2.40) circle (1.3pt);
\fill (7.80,-2.40) circle (1.3pt);
\fill (10.40,-1.44) circle (1.3pt);
\node[anchor=east] at (-0.15,-0.48) {1. PhotoRec};
\node[anchor=west] at (10.55,-1.44) {3. PhotoRec};
\draw[solid, thick] (0.00,-0.96) -- (2.60,-1.44) -- (5.20,-1.92) -- (7.80,-1.92) -- (10.40,-1.92);
\fill (0.00,-0.96) circle (1.3pt);
\fill (2.60,-1.44) circle (1.3pt);
\fill (5.20,-1.92) circle (1.3pt);
\fill (7.80,-1.92) circle (1.3pt);
\fill (10.40,-1.92) circle (1.3pt);
\node[anchor=east] at (-0.15,-0.96) {2. PhotoRec exp.};
\node[anchor=west] at (10.55,-1.92) {4. PhotoRec exp.};
\draw[solid, thick] (0.00,-1.92) -- (2.60,-3.84) -- (5.20,-3.84) -- (7.80,-3.84) -- (10.40,-3.84);
\fill (0.00,-1.92) circle (1.3pt);
\fill (2.60,-3.84) circle (1.3pt);
\fill (5.20,-3.84) circle (1.3pt);
\fill (7.80,-3.84) circle (1.3pt);
\fill (10.40,-3.84) circle (1.3pt);
\node[anchor=east] at (-0.15,-1.92) {4. PhotoRec all};
\node[anchor=west] at (10.55,-3.84) {8. PhotoRec all};
\draw[dashed] (0.00,-3.84) -- (2.60,-2.88) -- (5.20,-3.36) -- (7.80,-3.36) -- (10.40,-3.36);
\fill (0.00,-3.84) circle (1.3pt);
\fill (2.60,-2.88) circle (1.3pt);
\fill (5.20,-3.36) circle (1.3pt);
\fill (7.80,-3.36) circle (1.3pt);
\fill (10.40,-3.36) circle (1.3pt);
\node[anchor=east] at (-0.15,-3.84) {8. Foremost};
\node[anchor=west] at (10.55,-3.36) {7. Foremost};
\draw[dashed] (0.00,-4.32) -- (2.60,-3.36) -- (5.20,-1.44) -- (7.80,-1.44) -- (10.40,-2.40);
\fill (0.00,-4.32) circle (1.3pt);
\fill (2.60,-3.36) circle (1.3pt);
\fill (5.20,-1.44) circle (1.3pt);
\fill (7.80,-1.44) circle (1.3pt);
\fill (10.40,-2.40) circle (1.3pt);
\node[anchor=east] at (-0.15,-4.32) {9. Foremost exp.};
\node[anchor=west] at (10.55,-2.40) {5. Foremost exp.};
\draw[solid, very thick] (0.00,-5.28) -- (2.60,-0.96) -- (5.20,-0.48) -- (7.80,-0.48) -- (10.40,-0.48);
\fill (0.00,-5.28) circle (1.3pt);
\fill (2.60,-0.96) circle (1.3pt);
\fill (5.20,-0.48) circle (1.3pt);
\fill (7.80,-0.48) circle (1.3pt);
\fill (10.40,-0.48) circle (1.3pt);
\node[anchor=east] at (-0.15,-5.28) {11. Scalpel};
\node[anchor=west] at (10.55,-0.48) {1. Scalpel};
\draw[solid, very thick] (0.00,-4.80) -- (2.60,-1.92) -- (5.20,-0.96) -- (7.80,-0.96) -- (10.40,-0.96);
\fill (0.00,-4.80) circle (1.3pt);
\fill (2.60,-1.92) circle (1.3pt);
\fill (5.20,-0.96) circle (1.3pt);
\fill (7.80,-0.96) circle (1.3pt);
\fill (10.40,-0.96) circle (1.3pt);
\node[anchor=east] at (-0.15,-4.80) {10. Scalpel exp.};
\node[anchor=west] at (10.55,-0.96) {2. Scalpel exp.};
\draw[dash dot] (0.00,-2.40) -- (2.60,-4.32) -- (5.20,-4.32) -- (7.80,-4.32) -- (10.40,-4.32);
\fill (0.00,-2.40) circle (1.3pt);
\fill (2.60,-4.32) circle (1.3pt);
\fill (5.20,-4.32) circle (1.3pt);
\fill (7.80,-4.32) circle (1.3pt);
\fill (10.40,-4.32) circle (1.3pt);
\node[anchor=east] at (-0.15,-2.40) {5. Scalpel3};
\node[anchor=west] at (10.55,-4.32) {9. Scalpel3};
\draw[densely dotted] (0.00,-2.88) -- (2.60,-4.80) -- (5.20,-4.80) -- (7.80,-4.80) -- (10.40,-4.80);
\fill (0.00,-2.88) circle (1.3pt);
\fill (2.60,-4.80) circle (1.3pt);
\fill (5.20,-4.80) circle (1.3pt);
\fill (7.80,-4.80) circle (1.3pt);
\fill (10.40,-4.80) circle (1.3pt);
\node[anchor=east] at (-0.15,-2.88) {6. tsk\_recover};
\node[anchor=west] at (10.55,-4.80) {10. tsk\_recover};
\draw[densely dotted] (0.00,-3.36) -- (2.60,-5.28) -- (5.20,-5.28) -- (7.80,-5.28) -- (10.40,-5.28);
\fill (0.00,-3.36) circle (1.3pt);
\fill (2.60,-5.28) circle (1.3pt);
\fill (5.20,-5.28) circle (1.3pt);
\fill (7.80,-5.28) circle (1.3pt);
\fill (10.40,-5.28) circle (1.3pt);
\node[anchor=east] at (-0.15,-3.36) {7. tsk\_recover 4.15};
\node[anchor=west] at (10.55,-5.28) {11. tsk\_recover 4.15};
\draw[densely dotted] (0.00,-1.44) -- (2.60,-2.40) -- (5.20,-2.88) -- (7.80,-2.88) -- (10.40,-2.88);
\fill (0.00,-1.44) circle (1.3pt);
\fill (2.60,-2.40) circle (1.3pt);
\fill (5.20,-2.88) circle (1.3pt);
\fill (7.80,-2.88) circle (1.3pt);
\fill (10.40,-2.88) circle (1.3pt);
\node[anchor=east] at (-0.15,-1.44) {3. tsk\_recover all};
\node[anchor=west] at (10.55,-2.88) {6. tsk\_recover all};
\end{tikzpicture}
 }
\caption{Rank of the eleven ranked configurations under each rule (recall over all
expected files). Line styles group the configurations of a tool: PhotoRec (solid),
Foremost (dashed), Scalpel (thick), Scalpel3 (dash-dotted), tsk\_recover (dotted).}
\label{fig:ranks}
\end{figure*}
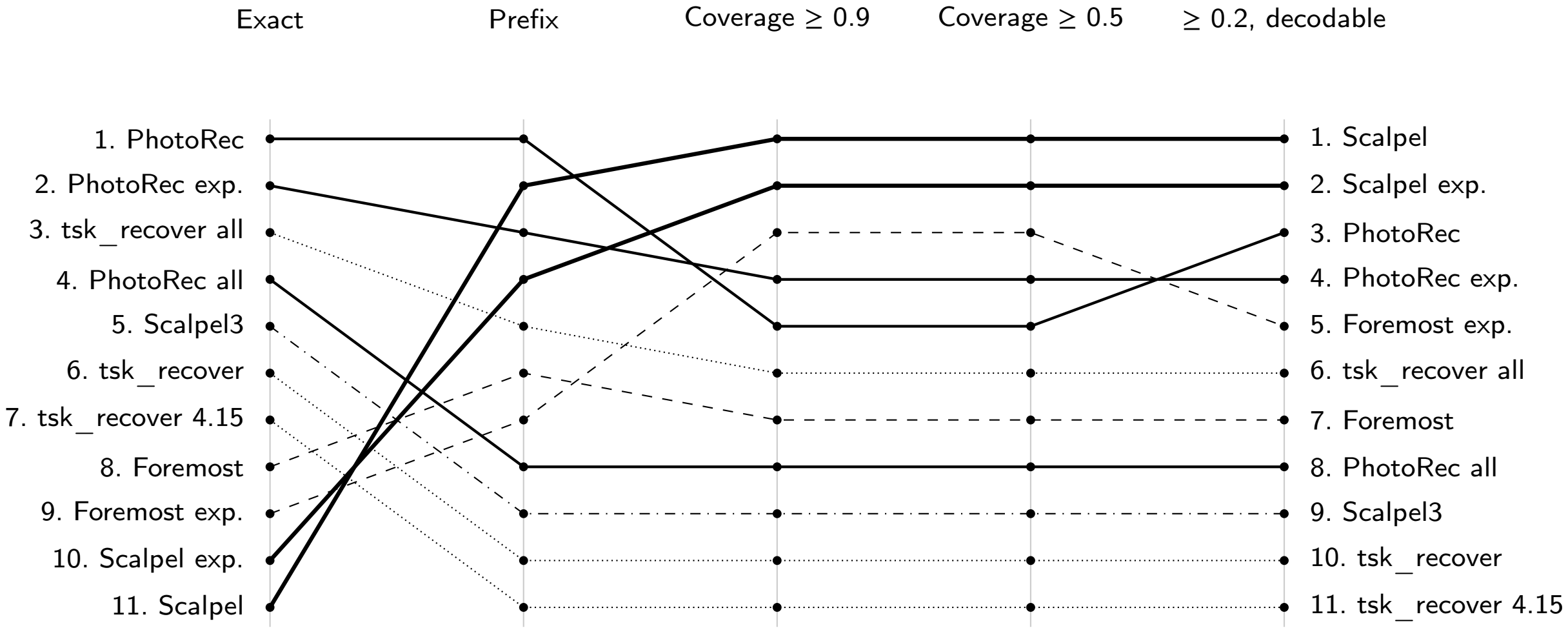

Table~\ref{tab:main} and Figure~\ref{fig:ranks} give the recall of the eleven ranked
configurations. Under the exact rule, PhotoRec is first (\rPhotorecExact), followed by its
expert configuration and by tsk\_recover on all files (\rTskAllExact); Foremost recovers
\rForemostExact{} and Scalpel is last (\rScalpelExact). Under the prefix rule, Scalpel
reaches the recall of PhotoRec (\rScalpelPrefix{} and \rPhotorecPrefix): it finds the start
of as many files, but its outputs continue after the end of the file. Under coverage 0.9,
Scalpel is first (\rScalpelNinety) and PhotoRec fifth (\rPhotorecNinety). The half-width
of the 95\% intervals reaches \ciHalfMax: the images differ much from one scenario to
another. The intervals are in the supplementary material.

The two versions of tsk\_recover give identical results on every image. In its default
configuration, tsk\_recover extracts deleted files only, and its recall over all expected
files (\rTskExact) reflects this choice.

\subsection{Q1: the rule changes the ranking}
\label{sec:q1}

\begin{table}[!htbp]
\centering
\caption{Substantial inversions per pair of rules (\nSubstantial{} in total). Cov.: coverage;
Decodable: coverage 0.2 and decodable.}
\label{tab:inversions}
\small
\begin{tabular}{lrrrr}
\toprule
 & Prefix & Cov. 0.9 & Cov. 0.5 & Decodable \\
\midrule
Exact & 13 & 17 & 16 & 14 \\
Prefix &  & 1 & 2 & 0 \\
Cov. 0.9 &  &  & 0 & 0 \\
Cov. 0.5 &  &  &  & 0 \\
\bottomrule
\end{tabular}
 \end{table}

The answer to Q1 is yes. We found \nSignificant{} significant inversions, of which
\nSubstantial{} are substantial (Table~\ref{tab:inversions}). Of these, \nWithExact{} oppose
the exact rule to another rule, and the others oppose the prefix rule to a coverage rule.
No inversion is found among the two coverage rules and the decodable rule. Scalpel or its expert configuration is one of the two configurations in
\nWithScalpel{} of the \nSubstantial{} inversions.

Some examples show their size. Between the exact rule and coverage 0.9, the difference
between Scalpel and PhotoRec goes from \dScalpelPhotorecExact{} to
\dScalpelPhotorecNinety, and the difference between Scalpel and Foremost from
\dScalpelForemostExact{} to \dScalpelForemostNinety. The difference between Foremost expert and tsk\_recover on all files goes from
\dForemostExpTskAllExact{} to \dForemostExpTskAllNinety. With a
Holm correction rule by rule, the count is \nSubstantialRule{} substantial inversions.

\subsection{Predictions}

P1 is confirmed for both pairs: the inversions between Scalpel and PhotoRec and between
Scalpel and Foremost are substantial, in the declared direction. P2 is confirmed: under
coverage 0.9, the strict precision of Scalpel is below that of PhotoRec (\pTwoPhotorec),
Foremost (\pTwoForemost) and tsk\_recover (\pTwoTsk), all significant. P4 is confirmed: on
the ten ext4 images, tsk\_recover recovers no deleted file (recall
\pFourRecall).

P3 is not confirmed (Table~\ref{tab:p3}). The four differences have the predicted sign, but
only one is significant after the Holm correction, in the overwritten scenario. With 8 to
12 images per scenario, the other three are not detected.

\begin{table}[!htbp]
\centering
\caption{Prediction P3: recall differences on deleted files under coverage 0.9, per
scenario.}
\label{tab:p3}
\small\setlength{\tabcolsep}{3pt}
\adjustbox{max width=\linewidth}{\begin{tabular}{lrlrrl}
\toprule
Scenario & Images & Comparison & Diff. & Holm $p$ & Confirmed \\
\midrule
Fragmented & 12 & tsk\_recover $-$ PhotoRec & $+$0.037 & 0.638 & no \\
Fragmented & 12 & tsk\_recover $-$ Foremost & $+$0.136 & 0.168 & no \\
Overwritten & 8 & PhotoRec $-$ tsk\_recover & $+$0.473 & 0.002 & yes \\
Without metadata & 8 & PhotoRec $-$ tsk\_recover & $+$0.394 & 0.096 & no \\
\bottomrule
\end{tabular}
 }
\end{table}

\subsection{Q2: metadata and carving}
\label{sec:q2}

\begin{table*}[!htbp]
\centering
\caption{Share of the expected files recovered under coverage 0.9 by metadata
(tsk\_recover, all files), by carving (at least one of the nine carving configurations), by
both or by neither.}
\label{tab:complementarity}
\small
\adjustbox{max width=\linewidth}{\begin{tabular}{lrrrrrrrr}
\toprule
 & \multicolumn{4}{c}{All expected files} & \multicolumn{4}{c}{Deleted or without metadata} \\
\cmidrule(lr){2-5}\cmidrule(lr){6-9}
 & Both & Metadata only & Carving only & Neither & Both & Metadata only & Carving only & Neither \\
\midrule
Simple & 0.876 & 0.001 & 0.123 & 0.000 & 0.754 & 0.000 & 0.246 & 0.000 \\
Fragmented & 0.756 & 0.024 & 0.200 & 0.020 & 0.559 & 0.002 & 0.399 & 0.040 \\
Overwritten & 0.760 & 0.001 & 0.207 & 0.031 & 0.426 & 0.000 & 0.498 & 0.076 \\
Without metadata & 0.336 & 0.000 & 0.415 & 0.249 & 0.336 & 0.000 & 0.415 & 0.249 \\
\midrule
FAT32 & 0.889 & 0.000 & 0.111 & 0.000 & 0.807 & 0.000 & 0.193 & 0.000 \\
exFAT & 0.804 & 0.000 & 0.196 & 0.000 & 0.661 & 0.000 & 0.339 & 0.000 \\
ext4 & 0.399 & 0.026 & 0.345 & 0.230 & 0.000 & 0.000 & 0.600 & 0.399 \\
NTFS & 0.754 & 0.005 & 0.229 & 0.013 & 0.581 & 0.003 & 0.394 & 0.022 \\
\midrule
All images & 0.711 & 0.008 & 0.221 & 0.061 & 0.512 & 0.001 & 0.382 & 0.105 \\
\bottomrule
\end{tabular}
 }
\end{table*}

Under coverage 0.9, \cAllBoth{} of the expected files are recovered both by metadata and
by carving, \cAllCarv{} by carving only, \cAllMeta{} by metadata only and \cAllNone{} by
neither (Table~\ref{tab:complementarity}). On the \nDelExpected{} files that are deleted or
without metadata, the shares are \cDelBoth, \cDelCarv, \cDelMeta{} and \cDelNone. Carving
is what recovers a file when its metadata are gone. On ext4, where the metadata of a
deleted file no longer give its blocks, \cDelExtCarv{} of these files are recovered by
carving only and none by metadata; the \cDelExtNone{} recovered by neither are mostly the
\nExtReformat{} files erased by the reformat. On the reformatted images, \cNoMetaCarv{} of
the files are recovered by carving only, and the \cNoMetaNone{} recovered by neither are
almost all these same erased files.

Here the carving side is the union of nine configurations, which includes the two Scalpel
configurations and their large outputs. An examiner who runs one carver gets less: on the
files deleted or left without metadata, PhotoRec alone recovers \delPhotorecNinety{} under
coverage 0.9, against \delTskAllNinety{} for metadata and \cDelCarvAny{} for the union of the
nine carving configurations. Under the exact rule and over all expected files, the picture
is different: \cExactBoth{} of the files are recovered by both, \cExactMeta{} by metadata only and
\cExactCarv{} by carving only. In the fragmented scenario, \cExactFragMeta{} of the files
are recovered exactly by metadata only and \cExactFragCarv{} by carving only: metadata are
what gives a fragmented file back in one piece.

\subsection{Q3: scenarios and file systems}

\begin{table*}[!htbp]
\centering
\caption{Recall under coverage 0.9 per scenario and per file system, over all expected
files (best of each column in bold).}
\label{tab:scenarios}
\small
\adjustbox{max width=\linewidth}{\begin{tabular}{lrrrrrrrr}
\toprule
 & \multicolumn{4}{c}{Scenario} & \multicolumn{4}{c}{File system} \\
\cmidrule(lr){2-5}\cmidrule(lr){6-9}
Configuration & Simple & Fragmented & Overwritten & Without metadata & FAT32 & exFAT & ext4 & NTFS \\
\midrule
Scalpel & \textbf{0.999} & \textbf{0.953} & \textbf{0.967} & \textbf{0.751} & \textbf{1.000} & \textbf{1.000} & \textbf{0.741} & \textbf{0.982} \\
Scalpel, expert & \textbf{0.999} & 0.945 & \textbf{0.967} & \textbf{0.751} & \textbf{1.000} & \textbf{1.000} & 0.732 & \textbf{0.982} \\
Foremost, expert & 0.992 & 0.771 & 0.962 & 0.745 & 0.941 & 0.952 & 0.626 & 0.970 \\
PhotoRec, expert & 0.976 & 0.553 & 0.939 & 0.732 & 0.796 & 0.832 & 0.599 & 0.957 \\
PhotoRec & 0.974 & 0.520 & 0.936 & 0.730 & 0.802 & 0.799 & 0.585 & 0.952 \\
tsk\_recover, all files & 0.877 & 0.780 & 0.762 & 0.336 & 0.889 & 0.804 & 0.425 & 0.758 \\
Foremost & 0.856 & 0.418 & 0.813 & 0.635 & 0.696 & 0.700 & 0.503 & 0.803 \\
PhotoRec, all formats & 0.637 & 0.334 & 0.604 & 0.476 & 0.518 & 0.524 & 0.374 & 0.621 \\
Scalpel3, 4,096-byte blocks & 0.542 & 0.106 & 0.554 & 0.318 & 0.464 & 0.469 & 0.249 & 0.313 \\
tsk\_recover 4.12.1 & 0.377 & 0.280 & 0.180 & 0.336 & 0.463 & 0.382 & 0.000 & 0.342 \\
tsk\_recover 4.15.0 & 0.377 & 0.280 & 0.180 & 0.336 & 0.463 & 0.382 & 0.000 & 0.342 \\
\midrule
Still in the image & 1.000 & 1.000 & 0.969 & 0.754 & 1.000 & 1.000 & 0.794 & 0.989 \\
Images & 12 & 12 & 8 & 8 & 10 & 10 & 10 & 10 \\
\bottomrule
\end{tabular}
 }
\end{table*}

Table~\ref{tab:scenarios} gives the recall under coverage 0.9 per scenario and per file
system. In the simple scenario, PhotoRec covers \sPhotorecSimple{} of the files and Foremost
\sForemostSimple. Fragmentation is what separates the carvers: PhotoRec falls to
\sPhotorecFrag{} and Foremost to \sForemostFrag, while Scalpel stays at \sScalpelFrag,
because each of its outputs runs from a header over the interleaved chunks of several
files. tsk\_recover on all files recovers \sTskAllFrag{} of the files of this scenario. When
deleted data have been overwritten in part, PhotoRec still covers \sPhotorecOver{} of the
files and tsk\_recover on all files \sTskAllOver. After a reformat, a quarter of the files
are no longer in the image (Section~\ref{sec:dataset}); PhotoRec, Foremost and Scalpel
recover between \sForemostNoMeta{} and \sScalpelNoMeta{} of the expected files, for
\presentNoMeta{} still present, and tsk\_recover \sTskAllNoMeta. On the
reformatted FAT32 and exFAT images, tsk\_recover finds old directory entries and recovers
\tskReformatFat{} and \tskReformatExfat{} of the files; on NTFS it recovers none.

ext4 has the lowest recall of the four file systems for every configuration: PhotoRec
covers \sPhotorecExt{} of the files, tsk\_recover on all files \sTskAllExt{} and tsk\_recover
in its default configuration none, for \presentExt{} of the files still in the image. Two
facts add up: the reformat erased the files of two images, and tsk\_recover finds no
usable metadata for a file deleted on ext4.

\subsection{Q4: precision, volume and expert configurations}
\label{sec:q4}

\begin{table*}[!htbp]
\centering
\caption{Outputs, strict precision (coverage 0.9), operational precision, classes of the
outputs and volume written per GB of image, on the images with a result. Configurations
are ordered by operational precision.}
\label{tab:q4}
\small
\adjustbox{max width=\linewidth}{\begin{tabular}{lrrrrrrrrrr}
\toprule
 & & & \multicolumn{2}{c}{Precision} & \multicolumn{5}{c}{Share of the outputs per class} & \\
\cmidrule(lr){4-5}\cmidrule(lr){6-10}
Configuration & Images & Outputs & Strict & Operational & Complete & Truncation & Piece & Valid, not expected & Junk & Written/GB \\
\midrule
Scalpel3, 4,096-byte blocks & 25 & 9,963 & 0.996 & 0.999 & 0.996 & 0.001 & 0.002 & 0.000 & 0.001 & 0.35 \\
PhotoRec & 40 & 31,990 & 0.652 & 0.996 & 0.648 & 0.014 & 0.334 & 0.000 & 0.004 & 0.45 \\
PhotoRec, expert & 39 & 49,613 & 0.427 & 0.980 & 0.417 & 0.012 & 0.551 & 0.000 & 0.020 & 0.74 \\
tsk\_recover, all files & 40 & 19,895 & 0.960 & 0.963 & 0.955 & 0.006 & 0.001 & 0.000 & 0.037 & 0.47 \\
Foremost & 40 & 62,198 & 0.289 & 0.941 & 0.226 & 0.037 & 0.678 & 0.017 & 0.042 & 1.27 \\
tsk\_recover 4.12.1 & 40 & 8,620 & 0.914 & 0.916 & 0.899 & 0.014 & 0.003 & 0.001 & 0.083 & 0.20 \\
tsk\_recover 4.15.0 & 40 & 8,620 & 0.914 & 0.916 & 0.899 & 0.014 & 0.003 & 0.001 & 0.083 & 0.20 \\
Foremost, expert & 40 & 1,786,950 & 0.013 & 0.671 & 0.010 & 0.026 & 0.635 & 0.001 & 0.328 & 18.96 \\
Scalpel, expert & 40 & 1,831,550 & 0.013 & 0.658 & 0.006 & 0.033 & 0.620 & 0.002 & 0.339 & 51.73 \\
Scalpel & 40 & 1,811,916 & 0.014 & 0.651 & 0.005 & 0.040 & 0.606 & 0.005 & 0.344 & 56.04 \\
PhotoRec, all formats & 40 & 184,940 & 0.073 & 0.456 & 0.073 & 0.002 & 0.381 & 0.000 & 0.544 & 0.66 \\
\bottomrule
\end{tabular}
 }
\end{table*}

The recall of Scalpel under coverage rules has a price (Table~\ref{tab:q4}). On the
\nImages{} images, Scalpel writes \xScalpel{} outputs for \nExpected{} expected files and
\scalpelWrittenTB~TB for 20~GiB of images, \wScalpelInt~GB per GB. Its strict precision is
\pScalpelNinety, and \jScalpel{} of its outputs are junk. Scalpel expert writes
\wScalpelExp~GB per GB and Foremost expert \wForemostExp~GB per GB, the latter for a strict
precision of \pForemostExpNinety. The other configurations of Table~\ref{tab:q4} write less
than 1.3~GB per GB.

Operational precision corrects strict precision for outputs that are useful without being
the single match of a file. PhotoRec has a strict precision of \pPhotorecNinety{} under
coverage 0.9 and an operational precision of \oPhotorec: \ePhotorec{} of its \xPhotorec{}
outputs are pieces of expected files, such as images embedded in documents. Scalpel3 has the highest operational precision (\oScalpelThree) and
almost only complete files (\kScalpelThree), on the 25 images where it has a result.
Enabling all the signatures of PhotoRec is costly: \jPhotorecAll{} of the outputs are junk,
and the operational precision falls to \oPhotorecAll.

\begin{table*}[!htbp]
\centering
\caption{Paired recall differences between configurations of the same tool
($^{*}$: significant after the Holm correction of the primary criterion).}
\label{tab:expert}
\small
\begin{tabular}{lrrrrr}
\toprule
Comparison & Exact & Prefix & Coverage $\geq$ 0.9 & Coverage $\geq$ 0.5 & $\geq$ 0.2, decodable \\
\midrule
PhotoRec: expert $-$ default & $-$0.010 & $-$0.009 & $+$0.012 & $+$0.041 & $-$0.001 \\
PhotoRec: all formats $-$ default & $-$0.268$^{*}$ & $-$0.272$^{*}$ & $-$0.276$^{*}$ & $-$0.275$^{*}$ & $-$0.273$^{*}$ \\
Foremost: expert $-$ default & 0.000 & $-$0.001$^{*}$ & $+$0.197$^{*}$ & $+$0.216$^{*}$ & $+$0.080$^{*}$ \\
Scalpel: expert $-$ default & $+$0.103$^{*}$ & $-$0.026$^{*}$ & $-$0.002 & 0.000 & $-$0.070$^{*}$ \\
tsk\_recover: all files $-$ deleted only & $+$0.423$^{*}$ & $+$0.423$^{*}$ & $+$0.422$^{*}$ & $+$0.422$^{*}$ & $+$0.423$^{*}$ \\
tsk\_recover: 4.15.0 $-$ 4.12.1 & 0.000 & 0.000 & 0.000 & 0.000 & 0.000 \\
\bottomrule
\end{tabular}
 \end{table*}

Table~\ref{tab:expert} compares the configurations of each tool. For PhotoRec, no
difference between the expert and the default configurations is detected, and enabling
all signatures lowers the recall by 0.27 under every rule: additional signatures cut
expected files. For Foremost, the expert configuration does not change exact recall and
raises coverage (\gForemostExpNinety{} under coverage 0.9), at the cost seen above. For
Scalpel, the expert configuration raises exact recall (\gScalpelExpExact) and lowers the
recall of the decodable rule. Extracting allocated files with tsk\_recover adds 0.42 under
every rule, as expected from its definition.

\subsection{Sensitivity analyses}
\label{sec:sensitivity}

The answer to Q1 does not depend on the choices of the analysis. On deleted files only,
\nSensDeleted{} substantial inversions are found. On the \nSensCommonImages{} images where
all ranked configurations have a result, \nSensCommon{} are found; on these images,
Scalpel3 has an exact recall of \commonScalpelThreeExact, against \commonPhotorecExact{}
for PhotoRec. Mean coverage in blocks of 4,096 bytes differs from coverage in blocks of
512 bytes by at most \blockGapMax.

The optimal assignment matters for the tools that write overlapping outputs. The greedy
assignment recovers up to \greedyWorst{} files fewer (\greedyWorstName, rule
\greedyWorstRule), and it gives the same counts as the optimal one for PhotoRec under
every rule. The order measure of the retained pairs is at least \orderMin{} for every
configuration. The in-place measure of the pairs retained under coverage 0.9 is
\inPlacePhotorec{} for PhotoRec and \inPlaceScalpel{} for Scalpel: under a coverage rule,
the assignment may retain any output that contains the file, whether or not the output
starts with it. The prefix rule is the one that reads whether a usable copy exists.

The internal check found \nInternalCheck{} exact copies covered at less than 100\%, over
all configurations. Those matched under the exact rule concern \nInternalFiles{} expected
files out of \nExpected{} over all configurations, whose content is repeated or present
elsewhere in the image, so that the location step may place an output at another
occurrence. This is a limit of the location step. It has no effect on the exact and prefix
rules, and it changes a recall under a coverage rule by at most \internalShare.

\subsection{Cost}
\label{sec:cost}

Cost was measured apart from the ranking, on one image of 16~GiB forged by the same
procedure (FAT32, simple scenario, 9,671 files, 4.9~GB, about 30\% of the volume), on a
virtual machine reserved for it, with 16 cores of an AMD EPYC 7413 and 64~GB of memory.
Each configuration ran once, one after the other, with a limit of 24~h. The image was read
from memory. The outputs were written to a network file system, counted and deleted,
without being evaluated, so that the times of the configurations that write much include
network writes. Table~\ref{tab:cost} gives the wall time, the processor time and the peak
memory of the tool alone, with the number and the volume of its outputs.

\begin{table*}[!htbp]
\centering
\caption{Cost on a 16~GiB image, one run per configuration, ordered by wall time: wall
time, throughput over the size of the image (completed runs only), processor time (user and
system), peak memory of the tool, outputs and volume written. For a run that did not
complete, the figures are those at its end. $^{a}$~Run with the option \texttt{-Y cpu},
which selects inference on the processor (see the deviations).}
\label{tab:cost}
\small
\adjustbox{max width=\linewidth}{\begin{tabular}{lrrrrrrl}
\toprule
Configuration & Wall time (s) & MiB/s & Processor time (s) & Peak memory (MiB) & Outputs & Written (GB) & End \\
\midrule
tsk\_recover 4.12.1 & 324 & 50.6 & 49 & 21 & 4,860 & 17.4 & completed \\
tsk\_recover 4.15.0 & 447 & 36.6 & 48 & 10 & 4,860 & 17.4 & completed \\
tsk\_recover, all files & 541 & 30.3 & 48 & 21 & 9,696 & 19.9 & completed \\
PhotoRec & 602 & 27.2 & 30 & 78 & 10,168 & 4.8 & completed \\
PhotoRec, expert & 836 & 19.6 & 122 & 79 & 12,386 & 7.1 & completed \\
Foremost & 1,106 & 14.8 & 261 & 223 & 26,915 & 13.2 & completed \\
PhotoRec, all formats & 7,422 & 2.2 & 99 & 80 & 163,278 & 15.1 & completed \\
Scalpel, expert & 20,458 & 0.8 & 1,342 & 190 & 704,274 & 444.4 & completed \\
Foremost, expert & 20,864 & 0.8 & 1,187 & 223 & 688,554 & 160.0 & completed \\
Scalpel & 23,397 & 0.7 & 1,400 & 189 & 696,621 & 489.6 & completed \\
Scalpel3, 512-byte blocks$^{a}$ & 32,037 & -- & 382,202 & 59,128 & 9,053 & 3.2 & segmentation fault \\
Scalpel3, 4,096-byte blocks$^{a}$ & 52,429 & -- & 516,758 & 33,573 & 6,250 & 2.9 & crash, code 255 \\
\bottomrule
\end{tabular}
 }
\end{table*}

Except for Scalpel3, processor time is at most \costCpuShareMax{} of wall time
(\costCpuShareMaxName). These tools spend their time reading the image
and writing their outputs, so their wall times depend on the storage as much as on the
tool. The three tsk\_recover configurations and PhotoRec finish within
\costQuickMaxMin~min. PhotoRec with all formats takes \costPhotorecAllH~h for
\costPhotorecAllCpu~s of processor time. Scalpel, Scalpel expert and Foremost expert take
\costSlowMinH{} to \costSlowMaxH~h, and Scalpel writes \costScalpelGB~GB, \costScalpelRatio{}
times the size of the image. No configuration other than Scalpel3 needs more than
\costPeakOthersMax~MiB of memory.

\ifdefined\costTskOrphans
tsk\_recover writes \costTskTimes{} times the volume of the \costTskDeleted{} deleted files
(\costTskDeletedGB~GB). The difference comes from \costTskOrphans{} orphan entries that The
Sleuth Kit finds in data that has the form of a FAT directory entry: most of their names are
fragments of words, and their announced sizes reach \costTskOrphanMaxGiB~GiB. When the
clusters that follow the first cluster of such an entry are free, as most clusters of this
image are, tsk\_recover writes the entry whole. These entries account for
\costTskOrphanGB~GB, under \costTskOrphanNames{} distinct names; an entry replaces the file
written for an earlier entry of the same name. On the \costTskMainImages{} images of the
simple and fragmented scenarios of the main campaign where tsk\_recover recovers files, it
writes at most \costTskMainExcessKB~kB more than the deleted files.
\fi

Neither Scalpel3 configuration completed. They used on average \costScalThreeCores{} cores
(512-byte blocks) and \costScalThreeFourCores{} (4,096-byte blocks). With 512-byte blocks,
Scalpel3 stopped after \costScalThreeH~h with a segmentation fault, at a peak memory of
\costScalThreePeakGiB~GiB. With 4,096-byte blocks, it stopped after \costScalThreeFourH~h
with exit code 255 after its own crash message, at a peak of
\costScalThreeFourPeakGiB~GiB. These are the two failures seen in the main campaign
(Section~\ref{sec:tools}). Following the preregistration, a failure of the tool is not measured
again, so the cost of Scalpel3 on this image is not known; it exceeds \costScalThreeFourH~h with 4,096-byte blocks.
 
\subsection{A public dataset}
\label{sec:nist}

\begin{table*}[!htbp]
\centering
\caption{NIST graphic file carving images (2023), default configurations and PhotoRec with
all formats: files recovered
out of \nistExpected{} under our rules and under the rule of AutoDFBench, applied by its
code to the same outputs.}
\label{tab:nist}
\small
\begin{tabular}{lrrrrrr}
\toprule
Configuration & Outputs & Exact & Coverage $\geq$ 0.9 & Coverage $\geq$ 0.5 & $\geq$ 0.2, decodable & AutoDFBench \\
\midrule
PhotoRec & 68 & 30 & 48 & 49 & 48 & 46 \\
PhotoRec, all formats & 2,427 & 24 & 36 & 37 & 36 & 34 \\
Foremost & 51 & 26 & 33 & 36 & 33 & 32 \\
Scalpel & 164,077 & 2 & 63 & 78 & 30 & 24 \\
\bottomrule
\end{tabular}
 \end{table*}

Before the campaign, we applied the method to the \nistImages{} images of the NIST graphic
file carving set, with the ground truth of AutoDFBench (\nistExpected{} files), for the
default configurations of PhotoRec, Foremost and Scalpel and for PhotoRec with all formats;
the expert configurations were not yet frozen. Each output was judged by our rules and by the rule of AutoDFBench,
through its published code (Table~\ref{tab:nist}). These results were seen before the main
campaign and grounded prediction P1. Scalpel is last under the exact rule (\nistScalpelExact{}
files), first under coverage 0.9 (\nistScalpelNinety) and last under the rule of
AutoDFBench (\nistScalpelAuto), with \nistScalpelOutputs{} outputs for \nistExpected{}
expected files.

Our decodable rule and that of AutoDFBench differ on six pairs of tool and image, always in
the same direction, and each difference is explained by what the rule calls recovered. In
the first kind, the output has all the bytes of the original in order, but foreign blocks
inserted at a fragment boundary shift the rest: the image is sheared, the byte-by-byte
similarity of AutoDFBench is close to zero, and our coverage is 0.997. In the second
kind, the output contains the whole original followed by much else, and their similarity,
which relates identical bytes to everything compared, falls below 0.2. This comparison led
us to add the in-place measure to the specification, before the campaign.

\section{Discussion}
\label{sec:discussion}

\paragraph{What a rule calls recovered}
The exact rule asks for the file and nothing else. It suits a tool that validates the
structure of what it writes, and it counts as lost a file whose every byte is in an output
that does not stop at the right place. Scalpel finds the start of as many files as
PhotoRec and is last under this rule. The coverage rules ask whether the bytes are
somewhere in the outputs. They credit a carver for bytes that it wrote without knowing
what they were: Scalpel is first with a strict precision of \pScalpelNinety. The decodable
rule adds a decoding test to a low coverage threshold. On our images, where most files are
documents, no inversion separates it from the coverage rules; on the NIST images, all of
image formats, it puts Scalpel last. None of these rules is wrong. Each answers a
question, and a ranking should be read with its rule.

\paragraph{Recall is not enough}
A recall under a coverage rule should be read with the number of outputs and the volume
written. An examiner who receives 1.8 million files for 26,584 expected ones has not
recovered them in any practical sense, and \wScalpelInt~GB written per GB of image is a
cost on a real disk. Strict precision alone is too severe in the other direction, since pieces of
expected files are useful. Reporting the classes of the outputs gives both readings.

\paragraph{Which tool for which case}
On these images, PhotoRec in its default configuration has the highest exact recall, an
operational precision of \oPhotorec{} and a small written volume. tsk\_recover gives exact
and complete files with the highest strict precision among the configurations measured on
all images, and it gives fragmented files back in one piece, but it recovers nothing when
the metadata are gone. The two are complementary, and using both recovers more than either.
The expert configurations bring little: none improves a tool under every rule, and those of
Foremost and Scalpel write tens of GB per GB.

\paragraph{Limits}
The dataset has \nImages{} images of 512~MiB, with two or three images per combination of
file system and scenario: the intervals are wide, and three of the four comparisons of P3
are not detected. On simulated campaigns of 40 images, the test detects a shift of 0.15 on
the logistic scale with a power of 0.54. The files are mostly PDF, older Office formats, JPEG and GIF, of at most
8~MiB. Fragmentation is produced by interleaved writes and is not tuned on the
fragmentation of real volumes; storage that erases freed blocks, such as solid state
drives \citep{bell2010}, is not covered. The
analysis was preregistered after the acquisition, on per-image evaluations that already
existed. The images are files, on which the discard issued by the ext4 format erases the
data; a disk that ignores this command would keep them. Scalpel3 was not measured in its default configuration, which cannot run, and it
has a result on 25 images only; its comparison with the other tools is descriptive. Each
tool ran with one default and at most two other configurations. The location step
misplaces the bytes of \nInternalFiles{} files whose content is repeated in the image.

\section{Deviations from the preregistration}

Every deviation is recorded in the deposit of the results \citep{resultsdeposit}, with its date and its reason.
\begin{itemize}
\item The descriptive measures of Q4 and of the sensitivity analyses are computed by a
script written after the deposit, from the per-image results, with the measures listed in
the preregistration.
\ifdefined\nCostMeasured
\item For the cost measurement, the 16~GiB image is filled to about 30\% and not 60\%,
because the eligible corpus is exhausted; each configuration runs once, with a limit of
24~h, and the outputs are written to a network file system, counted and deleted.
The node of this measurement has an NVIDIA card, and the inference library of Scalpel3,
built without support for it, made Scalpel3 refuse to start. Its two configurations were
run again with the option \texttt{-Y cpu}, which selects inference on the processor; this
is what Scalpel3 does by itself on a node without such a card, such as the node of the main campaign.
\fi
\item The share of the expected files that are still in the image is a description of the
dataset added after the analysis; it changes no criterion and no denominator.
\end{itemize}

\section{Conclusion}

On \nImages{} images whose content is known byte by byte, the order of the eleven ranked
configurations of file recovery tools (of the twelve measured) depends on the rule that decides when a file is
recovered: \nSubstantial{} substantial inversions were found between five rules. Scalpel is
last when the output must be the file and first when the bytes only have to be somewhere
in the outputs. Metadata and carving recover different files, and carving alone recovers
38\% of the files that are deleted or left without metadata. An evaluation should state its matching rule, justify it by the
question that it answers, and report the number of outputs and the written volume with
recall.

\printcredits

\section*{Declaration of competing interest}

The author declares no known competing financial interests or personal relationships that
could have appeared to influence the work reported in this paper.

\section*{Funding}

This research did not receive any specific grant from funding agencies in the public,
commercial, or not-for-profit sectors.

\section*{Data availability}

The preregistration, the evaluation specification, the reference implementation of the
matching and its tests, the image forgers, the tool configurations with their pinned
packages and the ground truth of the \nImages{} images are deposited on Zenodo
\citep{prereg}. The per-image result files, which can be checked against the digests of
this deposit, the campaign logs, every analysis output and the code that derives the numbers
and tables of this article are deposited on Zenodo \citep{resultsdeposit}.
The images themselves are not redistributed: they hold files of the dataset of
\citet{dubettier2023}, some of which were collected on the internet with no licence known
to allow their redistribution. They are available from the author on request for research use.

\section*{Declaration of generative AI and AI-assisted technologies in the manuscript preparation process}

During the preparation of this work the author used generative AI tools based on large
language models to assist with the writing of software and analysis scripts and with the
drafting and revision of the text, to review the study protocol before its deposit, and to
review the manuscript before submission.
After using these tools, the author reviewed and edited the content as needed and takes full
responsibility for the content of the published article.

\bibliographystyle{cas-model2-names}

\clearpage
\onecolumn
\setcounter{section}{0}\setcounter{table}{0}\setcounter{figure}{0}
\renewcommand{\thesection}{S\arabic{section}}
\renewcommand{\thetable}{S\arabic{table}}
\renewcommand{\thefigure}{S\arabic{figure}}
\renewcommand{\theHsection}{S\arabic{section}}
\renewcommand{\theHtable}{S\arabic{table}}
\renewcommand{\theHfigure}{S\arabic{figure}}
\section*{Supplementary material}
\suppressfloats[t]

All tables are produced by \texttt{article/tables.py} from the result files of the campaign.
Intervals are 95\% percentile intervals of a bootstrap over images.

\section{Campaign}

\begin{table}[pos=H]
\centering
\caption{Images with and without a result, per configuration, out of 40.}
\begin{tabular}{lrr}
\toprule
Configuration & With a result & Without \\
\midrule
PhotoRec & 40 & 0 \\
PhotoRec, expert & 39 & 1 \\
PhotoRec, all formats & 40 & 0 \\
Foremost & 40 & 0 \\
Foremost, expert & 40 & 0 \\
Scalpel & 40 & 0 \\
Scalpel, expert & 40 & 0 \\
Scalpel3, 4,096-byte blocks & 25 & 15 \\
tsk\_recover 4.12.1 & 40 & 0 \\
tsk\_recover 4.15.0 & 40 & 0 \\
tsk\_recover, all files & 40 & 0 \\
Scalpel3, 512-byte blocks & 2 & 38 \\
\bottomrule
\end{tabular}
 \end{table}

\section{Recall and strict precision under each rule}

\begin{table}[pos=H]
\centering
\caption{Exact rule: recall over all expected files and strict precision, 40 images.}
\begin{tabular}{lrlrl}
\toprule
Configuration & Recall & Interval & Strict precision & Interval \\
\midrule
PhotoRec & 0.757 & [0.658, 0.843] & 0.629 & [0.492, 0.787] \\
PhotoRec, expert & 0.747 & [0.645, 0.835] & 0.400 & [0.292, 0.549] \\
tsk\_recover, all files & 0.708 & [0.613, 0.795] & 0.946 & [0.910, 0.979] \\
PhotoRec, all formats & 0.489 & [0.427, 0.544] & 0.070 & [0.054, 0.092] \\
Scalpel3, 4,096-byte blocks & 0.364 & [0.270, 0.456] & 0.972 & [0.969, 0.976] \\
tsk\_recover 4.12.1 & 0.285 & [0.211, 0.361] & 0.878 & [0.794, 0.953] \\
tsk\_recover 4.15.0 & 0.285 & [0.211, 0.361] & 0.878 & [0.794, 0.953] \\
Foremost & 0.284 & [0.248, 0.316] & 0.121 & [0.111, 0.131] \\
Foremost, expert & 0.284 & [0.248, 0.316] & 0.004 & [0.004, 0.005] \\
Scalpel, expert & 0.167 & [0.150, 0.183] & 0.002 & [0.002, 0.003] \\
Scalpel & 0.064 & [0.057, 0.071] & 0.001 & [0.001, 0.001] \\
\bottomrule
\end{tabular}
 \end{table}

\begin{table}[pos=H]
\centering
\caption{Prefix rule: recall over all expected files and strict precision, 40 images.}
\begin{tabular}{lrlrl}
\toprule
Configuration & Recall & Interval & Strict precision & Interval \\
\midrule
PhotoRec & 0.768 & [0.679, 0.856] & 0.638 & [0.500, 0.795] \\
Scalpel & 0.768 & [0.678, 0.856] & 0.011 & [0.010, 0.012] \\
PhotoRec, expert & 0.760 & [0.665, 0.851] & 0.407 & [0.304, 0.561] \\
Scalpel, expert & 0.741 & [0.654, 0.826] & 0.011 & [0.010, 0.012] \\
tsk\_recover, all files & 0.708 & [0.614, 0.798] & 0.946 & [0.911, 0.981] \\
Foremost & 0.636 & [0.554, 0.718] & 0.272 & [0.245, 0.296] \\
Foremost, expert & 0.634 & [0.553, 0.717] & 0.009 & [0.008, 0.011] \\
PhotoRec, all formats & 0.497 & [0.439, 0.553] & 0.071 & [0.055, 0.093] \\
Scalpel3, 4,096-byte blocks & 0.373 & [0.272, 0.471] & 0.995 & [0.992, 0.997] \\
tsk\_recover 4.12.1 & 0.286 & [0.215, 0.360] & 0.881 & [0.799, 0.960] \\
tsk\_recover 4.15.0 & 0.286 & [0.215, 0.360] & 0.881 & [0.799, 0.960] \\
\bottomrule
\end{tabular}
 \end{table}

\begin{table}[pos=H]
\centering
\caption{Coverage 0.9: recall over all expected files and strict precision, 40 images.}
\begin{tabular}{lrlrl}
\toprule
Configuration & Recall & Interval & Strict precision & Interval \\
\midrule
Scalpel & 0.931 & [0.857, 0.984] & 0.014 & [0.013, 0.014] \\
Scalpel, expert & 0.928 & [0.854, 0.982] & 0.013 & [0.013, 0.014] \\
Foremost, expert & 0.872 & [0.792, 0.940] & 0.013 & [0.012, 0.014] \\
PhotoRec, expert & 0.797 & [0.701, 0.883] & 0.427 & [0.320, 0.574] \\
PhotoRec & 0.785 & [0.691, 0.874] & 0.652 & [0.501, 0.814] \\
tsk\_recover, all files & 0.719 & [0.623, 0.806] & 0.960 & [0.933, 0.985] \\
Foremost & 0.676 & [0.589, 0.759] & 0.289 & [0.262, 0.312] \\
PhotoRec, all formats & 0.509 & [0.447, 0.568] & 0.073 & [0.056, 0.096] \\
Scalpel3, 4,096-byte blocks & 0.373 & [0.277, 0.474] & 0.996 & [0.994, 0.998] \\
tsk\_recover 4.12.1 & 0.296 & [0.226, 0.372] & 0.914 & [0.850, 0.971] \\
tsk\_recover 4.15.0 & 0.296 & [0.226, 0.372] & 0.914 & [0.850, 0.971] \\
\bottomrule
\end{tabular}
 \end{table}

\begin{table}[pos=H]
\centering
\caption{Coverage 0.5: recall over all expected files and strict precision, 40 images.}
\begin{tabular}{lrlrl}
\toprule
Configuration & Recall & Interval & Strict precision & Interval \\
\midrule
Scalpel & 0.946 & [0.876, 0.996] & 0.014 & [0.013, 0.014] \\
Scalpel, expert & 0.946 & [0.875, 0.996] & 0.014 & [0.013, 0.014] \\
Foremost, expert & 0.931 & [0.862, 0.983] & 0.014 & [0.013, 0.014] \\
PhotoRec, expert & 0.835 & [0.750, 0.913] & 0.447 & [0.342, 0.594] \\
PhotoRec & 0.794 & [0.704, 0.881] & 0.659 & [0.513, 0.814] \\
tsk\_recover, all files & 0.738 & [0.643, 0.827] & 0.986 & [0.978, 0.994] \\
Foremost & 0.715 & [0.634, 0.794] & 0.306 & [0.280, 0.330] \\
PhotoRec, all formats & 0.519 & [0.459, 0.577] & 0.075 & [0.058, 0.097] \\
Scalpel3, 4,096-byte blocks & 0.374 & [0.277, 0.469] & 0.997 & [0.995, 0.998] \\
tsk\_recover 4.12.1 & 0.316 & [0.239, 0.393] & 0.974 & [0.956, 0.989] \\
tsk\_recover 4.15.0 & 0.316 & [0.239, 0.393] & 0.974 & [0.956, 0.989] \\
\bottomrule
\end{tabular}
 \end{table}

\begin{table}[pos=H]
\centering
\caption{0.2 and decodable: recall over all expected files and strict precision, 40 images.}
\begin{tabular}{lrlrl}
\toprule
Configuration & Recall & Interval & Strict precision & Interval \\
\midrule
Scalpel & 0.901 & [0.826, 0.955] & 0.013 & [0.012, 0.014] \\
Scalpel, expert & 0.831 & [0.758, 0.885] & 0.012 & [0.011, 0.013] \\
PhotoRec & 0.800 & [0.702, 0.889] & 0.658 & [0.517, 0.820] \\
PhotoRec, expert & 0.800 & [0.700, 0.887] & 0.424 & [0.314, 0.576] \\
Foremost, expert & 0.778 & [0.700, 0.846] & 0.011 & [0.011, 0.012] \\
tsk\_recover, all files & 0.715 & [0.619, 0.803] & 0.944 & [0.914, 0.971] \\
Foremost & 0.699 & [0.608, 0.779] & 0.295 & [0.270, 0.318] \\
PhotoRec, all formats & 0.527 & [0.462, 0.585] & 0.075 & [0.057, 0.096] \\
Scalpel3, 4,096-byte blocks & 0.378 & [0.283, 0.468] & 0.997 & [0.995, 0.998] \\
tsk\_recover 4.12.1 & 0.292 & [0.222, 0.368] & 0.889 & [0.818, 0.950] \\
tsk\_recover 4.15.0 & 0.292 & [0.222, 0.368] & 0.889 & [0.818, 0.950] \\
\bottomrule
\end{tabular}
 \end{table}

\clearpage
\section{Deleted files only}

\begin{table}[pos=H]
\centering
\caption{Recall on the files deleted or left without metadata, under the five rules.}
\begin{tabular}{lrrrrr}
\toprule
Configuration & Exact & Prefix & Coverage $\geq$ 0.9 & Coverage $\geq$ 0.5 & $\geq$ 0.2, decodable \\
\midrule
Scalpel & 0.063 & 0.750 & 0.893 & 0.907 & 0.858 \\
Scalpel, expert & 0.161 & 0.723 & 0.892 & 0.907 & 0.792 \\
Foremost, expert & 0.277 & 0.620 & 0.843 & 0.894 & 0.746 \\
PhotoRec, expert & 0.730 & 0.742 & 0.775 & 0.811 & 0.770 \\
PhotoRec & 0.739 & 0.750 & 0.765 & 0.774 & 0.771 \\
Foremost & 0.277 & 0.621 & 0.658 & 0.698 & 0.672 \\
tsk\_recover, all files & 0.494 & 0.494 & 0.512 & 0.546 & 0.499 \\
tsk\_recover 4.12.1 & 0.494 & 0.494 & 0.512 & 0.546 & 0.499 \\
tsk\_recover 4.15.0 & 0.494 & 0.494 & 0.512 & 0.546 & 0.499 \\
PhotoRec, all formats & 0.475 & 0.482 & 0.494 & 0.503 & 0.505 \\
Scalpel3, 4,096-byte blocks & 0.343 & 0.351 & 0.351 & 0.351 & 0.351 \\
\bottomrule
\end{tabular}
 \end{table}

\section{Scenarios and file systems}

\begin{table}[pos=H]
\centering
\caption{Simple scenario: recall under coverage 0.9 over all expected files, and strict precision.}
\begin{tabular}{lrlr}
\toprule
Configuration & Recall & Interval & Strict precision \\
\midrule
Scalpel, expert & 0.999 & [0.998, 1.000] & 0.014 \\
Scalpel & 0.999 & [0.998, 1.000] & 0.014 \\
Foremost, expert & 0.992 & [0.987, 0.995] & 0.014 \\
PhotoRec, expert & 0.976 & [0.973, 0.980] & 0.769 \\
PhotoRec & 0.974 & [0.971, 0.977] & 0.896 \\
tsk\_recover, all files & 0.877 & [0.752, 0.999] & 0.999 \\
Foremost & 0.856 & [0.825, 0.879] & 0.343 \\
PhotoRec, all formats & 0.637 & [0.627, 0.649] & 0.125 \\
Scalpel3, 4,096-byte blocks & 0.542 & [0.380, 0.653] & 0.996 \\
tsk\_recover 4.12.1 & 0.377 & [0.252, 0.499] & 0.999 \\
tsk\_recover 4.15.0 & 0.377 & [0.252, 0.499] & 0.999 \\
\bottomrule
\end{tabular}
 \end{table}

\begin{table}[pos=H]
\centering
\caption{Fragmented scenario: recall under coverage 0.9 over all expected files, and strict precision.}
\begin{tabular}{lrlr}
\toprule
Configuration & Recall & Interval & Strict precision \\
\midrule
Scalpel & 0.953 & [0.909, 0.996] & 0.013 \\
Scalpel, expert & 0.945 & [0.894, 0.996] & 0.013 \\
tsk\_recover, all files & 0.780 & [0.682, 0.880] & 0.895 \\
Foremost, expert & 0.771 & [0.662, 0.875] & 0.011 \\
PhotoRec, expert & 0.553 & [0.404, 0.711] & 0.165 \\
PhotoRec & 0.520 & [0.375, 0.675] & 0.325 \\
Foremost & 0.418 & [0.299, 0.552] & 0.188 \\
PhotoRec, all formats & 0.334 & [0.235, 0.437] & 0.030 \\
tsk\_recover 4.12.1 & 0.280 & [0.181, 0.380] & 0.755 \\
tsk\_recover 4.15.0 & 0.280 & [0.181, 0.380] & 0.755 \\
Scalpel3, 4,096-byte blocks & 0.106 & [0.000, 0.262] & 0.990 \\
\bottomrule
\end{tabular}
 \end{table}

\begin{table}[pos=H]
\centering
\caption{Overwritten scenario: recall under coverage 0.9 over all expected files, and strict precision.}
\begin{tabular}{lrlr}
\toprule
Configuration & Recall & Interval & Strict precision \\
\midrule
Scalpel & 0.967 & [0.945, 0.992] & 0.014 \\
Scalpel, expert & 0.967 & [0.945, 0.992] & 0.014 \\
Foremost, expert & 0.962 & [0.938, 0.987] & 0.014 \\
PhotoRec, expert & 0.939 & [0.915, 0.964] & 0.651 \\
PhotoRec & 0.936 & [0.911, 0.963] & 0.811 \\
Foremost & 0.813 & [0.785, 0.843] & 0.304 \\
tsk\_recover, all files & 0.762 & [0.691, 0.829] & 0.988 \\
PhotoRec, all formats & 0.604 & [0.577, 0.634] & 0.139 \\
Scalpel3, 4,096-byte blocks & 0.554 & [0.392, 0.653] & 0.996 \\
tsk\_recover 4.12.1 & 0.180 & [0.103, 0.252] & 0.976 \\
tsk\_recover 4.15.0 & 0.180 & [0.103, 0.252] & 0.976 \\
\bottomrule
\end{tabular}
 \end{table}

\begin{table}[pos=H]
\centering
\caption{Scenario without metadata: recall under coverage 0.9 over all expected files, and strict precision.}
\begin{tabular}{lrlr}
\toprule
Configuration & Recall & Interval & Strict precision \\
\midrule
Scalpel & 0.751 & [0.496, 0.998] & 0.014 \\
Scalpel, expert & 0.751 & [0.496, 0.998] & 0.013 \\
Foremost, expert & 0.745 & [0.492, 0.990] & 0.014 \\
PhotoRec, expert & 0.732 & [0.482, 0.972] & 0.755 \\
PhotoRec & 0.730 & [0.481, 0.970] & 0.882 \\
Foremost & 0.635 & [0.410, 0.854] & 0.337 \\
PhotoRec, all formats & 0.476 & [0.309, 0.635] & 0.072 \\
tsk\_recover 4.12.1 & 0.336 & [0.110, 0.616] & 0.999 \\
tsk\_recover 4.15.0 & 0.336 & [0.110, 0.616] & 0.999 \\
tsk\_recover, all files & 0.336 & [0.110, 0.616] & 0.997 \\
Scalpel3, 4,096-byte blocks & 0.318 & [0.143, 0.558] & 0.999 \\
\bottomrule
\end{tabular}
 \end{table}

\begin{table}[pos=H]
\centering
\caption{FAT32: recall under coverage 0.9 over all expected files, and strict precision.}
\begin{tabular}{lrlr}
\toprule
Configuration & Recall & Interval & Strict precision \\
\midrule
Scalpel, expert & 1.000 & [1.000, 1.000] & 0.013 \\
Scalpel & 1.000 & [1.000, 1.000] & 0.013 \\
Foremost, expert & 0.941 & [0.883, 0.980] & 0.012 \\
tsk\_recover, all files & 0.889 & [0.845, 0.940] & 0.946 \\
PhotoRec & 0.802 & [0.620, 0.922] & 0.609 \\
PhotoRec, expert & 0.796 & [0.594, 0.934] & 0.465 \\
Foremost & 0.696 & [0.530, 0.814] & 0.284 \\
PhotoRec, all formats & 0.518 & [0.395, 0.612] & 0.077 \\
Scalpel3, 4,096-byte blocks & 0.464 & [0.266, 0.603] & 0.998 \\
tsk\_recover 4.12.1 & 0.463 & [0.334, 0.626] & 0.901 \\
tsk\_recover 4.15.0 & 0.463 & [0.334, 0.626] & 0.901 \\
\bottomrule
\end{tabular}
 \end{table}

\begin{table}[pos=H]
\centering
\caption{exFAT: recall under coverage 0.9 over all expected files, and strict precision.}
\begin{tabular}{lrlr}
\toprule
Configuration & Recall & Interval & Strict precision \\
\midrule
Scalpel & 1.000 & [1.000, 1.000] & 0.015 \\
Scalpel, expert & 1.000 & [1.000, 1.000] & 0.014 \\
Foremost, expert & 0.952 & [0.908, 0.982] & 0.014 \\
PhotoRec, expert & 0.832 & [0.683, 0.932] & 0.380 \\
tsk\_recover, all files & 0.804 & [0.688, 0.910] & 0.930 \\
PhotoRec & 0.799 & [0.615, 0.921] & 0.901 \\
Foremost & 0.700 & [0.529, 0.831] & 0.285 \\
PhotoRec, all formats & 0.524 & [0.399, 0.615] & 0.076 \\
Scalpel3, 4,096-byte blocks & 0.469 & [0.268, 0.611] & 0.998 \\
tsk\_recover 4.12.1 & 0.382 & [0.319, 0.449] & 0.869 \\
tsk\_recover 4.15.0 & 0.382 & [0.319, 0.449] & 0.869 \\
\bottomrule
\end{tabular}
 \end{table}

\begin{table}[pos=H]
\centering
\caption{ext4: recall under coverage 0.9 over all expected files, and strict precision.}
\begin{tabular}{lrlr}
\toprule
Configuration & Recall & Interval & Strict precision \\
\midrule
Scalpel & 0.741 & [0.485, 0.931] & 0.013 \\
Scalpel, expert & 0.732 & [0.483, 0.924] & 0.013 \\
Foremost, expert & 0.626 & [0.381, 0.851] & 0.011 \\
PhotoRec, expert & 0.599 & [0.357, 0.824] & 0.275 \\
PhotoRec & 0.585 & [0.339, 0.811] & 0.414 \\
Foremost & 0.503 & [0.272, 0.721] & 0.271 \\
tsk\_recover, all files & 0.425 & [0.279, 0.537] & 1.000 \\
PhotoRec, all formats & 0.374 & [0.218, 0.520] & 0.043 \\
Scalpel3, 4,096-byte blocks & 0.249 & [0.060, 0.437] & 0.995 \\
tsk\_recover 4.12.1 & 0.000 & [0.000, 0.000] & -- \\
tsk\_recover 4.15.0 & 0.000 & [0.000, 0.000] & -- \\
\bottomrule
\end{tabular}
 \end{table}

\begin{table}[pos=H]
\centering
\caption{NTFS: recall under coverage 0.9 over all expected files, and strict precision.}
\begin{tabular}{lrlr}
\toprule
Configuration & Recall & Interval & Strict precision \\
\midrule
Scalpel & 0.982 & [0.969, 0.993] & 0.014 \\
Scalpel, expert & 0.982 & [0.969, 0.993] & 0.014 \\
Foremost, expert & 0.970 & [0.959, 0.979] & 0.014 \\
PhotoRec, expert & 0.957 & [0.941, 0.972] & 0.690 \\
PhotoRec & 0.952 & [0.936, 0.966] & 0.796 \\
Foremost & 0.803 & [0.779, 0.825] & 0.309 \\
tsk\_recover, all files & 0.758 & [0.490, 0.963] & 0.990 \\
PhotoRec, all formats & 0.621 & [0.604, 0.635] & 0.114 \\
tsk\_recover 4.12.1 & 0.342 & [0.214, 0.452] & 0.989 \\
tsk\_recover 4.15.0 & 0.342 & [0.214, 0.452] & 0.989 \\
Scalpel3, 4,096-byte blocks & 0.313 & [0.122, 0.505] & 0.991 \\
\bottomrule
\end{tabular}
 \end{table}

\clearpage
\section{Metadata and carving under the exact rule}

\begin{table}[pos=H]
\centering
\caption{Share of the expected files recovered under the exact rule by metadata, by carving, by both or by neither.}
\begin{tabular}{lrrrr}
\toprule
 & Both & Metadata only & Carving only & Neither \\
\midrule
Simple & 0.854 & 0.023 & 0.120 & 0.003 \\
Fragmented & 0.454 & 0.291 & 0.048 & 0.208 \\
Overwritten & 0.736 & 0.025 & 0.201 & 0.038 \\
Without metadata & 0.328 & 0.008 & 0.395 & 0.269 \\
FAT32 & 0.737 & 0.130 & 0.060 & 0.074 \\
exFAT & 0.659 & 0.126 & 0.136 & 0.080 \\
ext4 & 0.318 & 0.108 & 0.267 & 0.308 \\
NTFS & 0.723 & 0.035 & 0.215 & 0.027 \\
All images & 0.609 & 0.099 & 0.170 & 0.122 \\
\bottomrule
\end{tabular}
 \end{table}

\section{Assignment, in-place and order measures, block sizes}

\begin{landscape}
\begin{table}[pos=H]
\centering
\footnotesize
\caption{Files recovered by the optimal assignment under each rule, with in parentheses what the greedy assignment loses; mean in-place and order measures of the pairs retained under coverage 0.9; mean coverage in blocks of 512 and 4,096 bytes. Images with a result.}
\begin{tabular}{lrrrrrrrrr}
\toprule
Configuration & Exact & Prefix & Coverage $\geq$ 0.9 & Coverage $\geq$ 0.5 & $\geq$ 0.2, decodable & In place & Order & Blocks 512 & Blocks 4,096 \\
\midrule
PhotoRec & 20,125 & 20,422 & 20,869 & 21,097 & 21,035 & 0.995 & 0.999 & 0.806 & 0.805 \\
PhotoRec, expert & 19,846 & 20,196 & 21,176 & 22,199 & 21,013 & 0.979 & 0.999 & 0.911 & 0.909 \\
PhotoRec, all formats & 13,007 & 13,201 & 13,541 & 13,785 & 13,848 & 0.998 & 0.999 & 0.525 & 0.523 \\
Foremost & 7,556 & 16,900 & 17,958 ($+$1,399) & 19,018 ($+$1,500) & 18,358 ($+$1,049) & 0.927 & 0.999 & 0.823 & 0.820 \\
Foremost, expert & 7,556 & 16,865 & 23,194 ($+$238) & 24,756 ($+$185) & 20,457 ($+$1,048) & 0.103 & 0.999 & 0.947 & 0.946 \\
Scalpel & 1,706 & 20,410 & 24,738 ($+$139) & 25,157 ($+$30) & 23,671 ($+$1,509) & 0.300 & 0.997 & 0.947 & 0.947 \\
Scalpel, expert & 4,438 & 19,708 & 24,680 ($+$127) & 25,154 ($+$47) & 21,828 ($+$721) & 0.393 & 0.998 & 0.947 & 0.947 \\
Scalpel3, 4,096-byte blocks & 9,686 & 9,909 & 9,925 & 9,932 & 9,930 & 1.000 & 1.000 & 0.592 & 0.592 \\
tsk\_recover 4.12.1 & 7,572 & 7,590 & 7,877 & 8,394 ($+$1) & 7,662 ($+$1) & 0.971 & 0.999 & 0.318 & 0.318 \\
tsk\_recover 4.15.0 & 7,572 & 7,590 & 7,877 & 8,394 ($+$1) & 7,662 ($+$1) & 0.971 & 0.999 & 0.318 & 0.318 \\
tsk\_recover, all files & 18,825 & 18,827 & 19,106 & 19,625 ($+$1) & 18,785 ($+$2) & 0.988 & 0.999 & 0.738 & 0.738 \\
\bottomrule
\end{tabular}
 \end{table}

\section{Inversions}

\footnotesize
\begin{longtable}{llllllc}
\caption{Significant inversions between two rules: recall difference between the first and the second configuration under each rule.}\\
\toprule
First & Second & Rule & Difference & Rule & Difference & Substantial \\
\midrule
\endhead
Foremost & PhotoRec, all formats & Exact & $-$0.205 & Prefix & $+$0.139 & yes \\
Foremost & Scalpel & Exact & $+$0.220 & Prefix & $-$0.132 & yes \\
Foremost & Scalpel, expert & Exact & $+$0.117 & Prefix & $-$0.106 & yes \\
Foremost, expert & PhotoRec, all formats & Exact & $-$0.205 & Prefix & $+$0.138 & yes \\
Foremost, expert & Scalpel & Exact & $+$0.220 & Prefix & $-$0.133 & yes \\
Foremost, expert & Scalpel, expert & Exact & $+$0.117 & Prefix & $-$0.107 & yes \\
PhotoRec, all formats & Scalpel & Exact & $+$0.425 & Prefix & $-$0.271 & yes \\
PhotoRec, all formats & Scalpel, expert & Exact & $+$0.322 & Prefix & $-$0.245 & yes \\
Scalpel & Scalpel3, 4,096-byte blocks & Exact & $-$0.300 & Prefix & $+$0.395 & yes \\
Scalpel & Scalpel, expert & Exact & $-$0.103 & Prefix & $+$0.026 & yes \\
Scalpel & tsk\_recover 4.15.0 & Exact & $-$0.221 & Prefix & $+$0.482 & yes \\
Scalpel & tsk\_recover 4.12.1 & Exact & $-$0.221 & Prefix & $+$0.482 & yes \\
Scalpel3, 4,096-byte blocks & Scalpel, expert & Exact & $+$0.197 & Prefix & $-$0.369 & yes \\
Foremost & PhotoRec, all formats & Exact & $-$0.205 & Coverage $\geq$ 0.9 & $+$0.166 & yes \\
Foremost & Scalpel & Exact & $+$0.220 & Coverage $\geq$ 0.9 & $-$0.255 & yes \\
Foremost & Scalpel, expert & Exact & $+$0.117 & Coverage $\geq$ 0.9 & $-$0.253 & yes \\
Foremost, expert & PhotoRec, all formats & Exact & $-$0.205 & Coverage $\geq$ 0.9 & $+$0.363 & yes \\
Foremost, expert & tsk\_recover, all files & Exact & $-$0.424 & Coverage $\geq$ 0.9 & $+$0.154 & yes \\
PhotoRec & Scalpel & Exact & $+$0.693 & Coverage $\geq$ 0.9 & $-$0.146 & yes \\
PhotoRec & Scalpel, expert & Exact & $+$0.590 & Coverage $\geq$ 0.9 & $-$0.143 & yes \\
PhotoRec, expert & Scalpel & Exact & $+$0.682 & Coverage $\geq$ 0.9 & $-$0.134 & yes \\
PhotoRec, expert & Scalpel, expert & Exact & $+$0.580 & Coverage $\geq$ 0.9 & $-$0.132 & yes \\
PhotoRec, all formats & Scalpel & Exact & $+$0.425 & Coverage $\geq$ 0.9 & $-$0.421 & yes \\
PhotoRec, all formats & Scalpel, expert & Exact & $+$0.322 & Coverage $\geq$ 0.9 & $-$0.419 & yes \\
Scalpel & Scalpel3, 4,096-byte blocks & Exact & $-$0.300 & Coverage $\geq$ 0.9 & $+$0.557 & yes \\
Scalpel & tsk\_recover 4.15.0 & Exact & $-$0.221 & Coverage $\geq$ 0.9 & $+$0.634 & yes \\
Scalpel & tsk\_recover 4.12.1 & Exact & $-$0.221 & Coverage $\geq$ 0.9 & $+$0.634 & yes \\
Scalpel & tsk\_recover, all files & Exact & $-$0.644 & Coverage $\geq$ 0.9 & $+$0.212 & yes \\
Scalpel3, 4,096-byte blocks & Scalpel, expert & Exact & $+$0.197 & Coverage $\geq$ 0.9 & $-$0.555 & yes \\
Scalpel, expert & tsk\_recover, all files & Exact & $-$0.541 & Coverage $\geq$ 0.9 & $+$0.210 & yes \\
Foremost & PhotoRec, all formats & Exact & $-$0.205 & Coverage $\geq$ 0.5 & $+$0.197 & yes \\
Foremost & Scalpel & Exact & $+$0.220 & Coverage $\geq$ 0.5 & $-$0.231 & yes \\
Foremost & Scalpel, expert & Exact & $+$0.117 & Coverage $\geq$ 0.5 & $-$0.231 & yes \\
Foremost, expert & PhotoRec & Exact & $-$0.473 & Coverage $\geq$ 0.5 & $+$0.138 & yes \\
Foremost, expert & PhotoRec, all formats & Exact & $-$0.205 & Coverage $\geq$ 0.5 & $+$0.413 & yes \\
Foremost, expert & tsk\_recover, all files & Exact & $-$0.424 & Coverage $\geq$ 0.5 & $+$0.193 & yes \\
PhotoRec & Scalpel & Exact & $+$0.693 & Coverage $\geq$ 0.5 & $-$0.153 & yes \\
PhotoRec & Scalpel, expert & Exact & $+$0.590 & Coverage $\geq$ 0.5 & $-$0.153 & yes \\
PhotoRec, all formats & Scalpel & Exact & $+$0.425 & Coverage $\geq$ 0.5 & $-$0.428 & yes \\
PhotoRec, all formats & Scalpel, expert & Exact & $+$0.322 & Coverage $\geq$ 0.5 & $-$0.428 & yes \\
Scalpel & Scalpel3, 4,096-byte blocks & Exact & $-$0.300 & Coverage $\geq$ 0.5 & $+$0.573 & yes \\
Scalpel & tsk\_recover 4.15.0 & Exact & $-$0.221 & Coverage $\geq$ 0.5 & $+$0.631 & yes \\
Scalpel & tsk\_recover 4.12.1 & Exact & $-$0.221 & Coverage $\geq$ 0.5 & $+$0.631 & yes \\
Scalpel & tsk\_recover, all files & Exact & $-$0.644 & Coverage $\geq$ 0.5 & $+$0.208 & yes \\
Scalpel3, 4,096-byte blocks & Scalpel, expert & Exact & $+$0.197 & Coverage $\geq$ 0.5 & $-$0.573 & yes \\
Scalpel, expert & tsk\_recover, all files & Exact & $-$0.541 & Coverage $\geq$ 0.5 & $+$0.208 & yes \\
Foremost & PhotoRec, all formats & Exact & $-$0.205 & $\geq$ 0.2, decodable & $+$0.172 & yes \\
Foremost & Scalpel & Exact & $+$0.220 & $\geq$ 0.2, decodable & $-$0.202 & yes \\
Foremost & Scalpel, expert & Exact & $+$0.117 & $\geq$ 0.2, decodable & $-$0.132 & yes \\
Foremost, expert & PhotoRec, all formats & Exact & $-$0.205 & $\geq$ 0.2, decodable & $+$0.251 & yes \\
Foremost, expert & Scalpel & Exact & $+$0.220 & $\geq$ 0.2, decodable & $-$0.122 & yes \\
Foremost, expert & Scalpel, expert & Exact & $+$0.117 & $\geq$ 0.2, decodable & $-$0.052 & yes \\
PhotoRec, all formats & Scalpel & Exact & $+$0.425 & $\geq$ 0.2, decodable & $-$0.374 & yes \\
PhotoRec, all formats & Scalpel, expert & Exact & $+$0.322 & $\geq$ 0.2, decodable & $-$0.304 & yes \\
Scalpel & Scalpel3, 4,096-byte blocks & Exact & $-$0.300 & $\geq$ 0.2, decodable & $+$0.523 & yes \\
Scalpel & Scalpel, expert & Exact & $-$0.103 & $\geq$ 0.2, decodable & $+$0.070 & yes \\
Scalpel & tsk\_recover 4.15.0 & Exact & $-$0.221 & $\geq$ 0.2, decodable & $+$0.609 & yes \\
Scalpel & tsk\_recover 4.12.1 & Exact & $-$0.221 & $\geq$ 0.2, decodable & $+$0.609 & yes \\
Scalpel & tsk\_recover, all files & Exact & $-$0.644 & $\geq$ 0.2, decodable & $+$0.186 & yes \\
Scalpel3, 4,096-byte blocks & Scalpel, expert & Exact & $+$0.197 & $\geq$ 0.2, decodable & $-$0.453 & yes \\
Foremost & Foremost, expert & Prefix & $+$0.001 & Coverage $\geq$ 0.9 & $-$0.197 & no \\
PhotoRec & Scalpel, expert & Prefix & $+$0.027 & Coverage $\geq$ 0.9 & $-$0.143 & yes \\
Foremost & Foremost, expert & Prefix & $+$0.001 & Coverage $\geq$ 0.5 & $-$0.216 & no \\
Foremost, expert & PhotoRec & Prefix & $-$0.134 & Coverage $\geq$ 0.5 & $+$0.138 & yes \\
PhotoRec & Scalpel, expert & Prefix & $+$0.027 & Coverage $\geq$ 0.5 & $-$0.153 & yes \\
Foremost & Foremost, expert & Prefix & $+$0.001 & $\geq$ 0.2, decodable & $-$0.080 & no \\
\bottomrule
\end{longtable}
 \end{landscape}

\end{document}